%% file: fsrq_timing.tex
\documentclass[twocolumn]{aastex631}

\usepackage{amssymb}
\newcommand{\fb}{F_{\rm b}}
\newcommand{\rly}{R_{\rm Ly\alpha}}
\newcommand{\erest}{E_{\rm rest}}

\begin{document}

\title{Do the Hardest Fermi-LAT Photons from Flat Spectrum Radio Quasars Follow Their GeV Flares?}

\author{Sikandar Akbar}
\affiliation{Department of Physics, University of Kashmir, Srinagar 190006, India}
\email{darprince46@gmail.com}
\correspondingauthor{Sikandar Akbar}
\author{Zahir Shah}
\affiliation{Manipal Centre for Natural Sciences, Manipal Academy of Higher Education, Manipal, Karnataka 576104, India}
\email{zahir.shah@manipal.edu}

\author{Naseer Iqbal}
\affiliation{Department of Physics, University of Kashmir, Srinagar 190006, India}

\begin{abstract}
Flat spectrum radio quasars (FSRQs) emit photons above 100\,GeV both in flares and in quiescence. To interpret this, one must know how many hard photons would arrive in flares if their rate only followed the GeV flux. We calculate this number for 27 FSRQs from the fourth catalog of hard Fermi Large Area Telescope (LAT) sources (4FHL), using 2191 LAT photons above 20\,GeV and flares defined beforehand from the 0.1--100\,GeV light curves. The observed light curves and exposures predict 1276 photons in flares, and we find 1421. The ratio of observed to predicted photons is 1.11 (95\% interval 1.01--1.19 from resampling the sources). Part of this excess comes from errors in the measured flux of faint light-curve bins: simulations without any spectral change give a mean ratio of 1.03. Relative to the simulations the excess is 8\%, and the interval of the corrected ratio, 0.98--1.16, still allows no excess. The excess comes mainly from the strongest flares and is not detected above 50\,GeV. The 0.1--100\,GeV photon index hardens in flares by 0.16 on average, but the hard photons imply a change of only 0.06--0.08, so part of the hardening seen at GeV energies does not continue above 20\,GeV. PKS\,1510$-$089 behaves differently. After 2021 July its GeV flux was 3.0 times lower than in its earlier quiet periods, while its rate of photons above 20\,GeV stayed the same ($1.19\pm0.26$ times the earlier rate).
\end{abstract}


\section{Introduction}\label{sec:intro}

Blazars are radio-loud active galactic nuclei whose relativistic jets point close to our line of sight \citep{1995PASP..107..803U,2019ARA&A..57..467B}. Their spectral energy distributions have two broad humps: synchrotron emission at low energies and, at high energies, inverse Compton scattering of photons from inside or outside the jet, or hadronic processes \citep{2009ApJ...692...32D,2010ApJ...716...30A,1993A&A...269...67M,2013ApJ...768...54B}. In flat spectrum radio quasars (FSRQs) the accretion disk is luminous, and the broad-line region (BLR) and dusty torus provide dense external photon fields. These photons are the seed for external Compton scattering \citep{Sikora1994ApJ}, and they also absorb $\gamma$-rays above a few tens of GeV through pair production \citep{2003APh....18..377D,2010ApJ...717L.118P,2016ApJ...821..102B}. Both effects make FSRQs Compton dominated and faint at very high energies (VHE, $E>100$\,GeV).

Only a few FSRQs have been detected by ground-based Cherenkov telescopes, and most detections were triggered by GeV flares \citep{2011ApJ...730L...8A,2015ApJ...815L..22A,2015ApJ...815L..23A,2021A&A...647A.163M,2026A&A...706A.246H}. PKS\,1510$-$089 is the clearest exception: MAGIC detected it in low states \citep{2018A&A...619A.159M}, there is an indication of an excess above about 20\,GeV in its low-state spectrum from MAGIC and the Fermi Large Area Telescope \citep[LAT;][]{2022MNRAS.515.5242D}, and H.E.S.S. found that its VHE flux did not drop significantly when the GeV and optical jet emission faded in 2021 \citep{Hess2023PKS1510}. The LAT can also detect photons at these energies, up to about 2\,TeV. Recently, the blazar S5\,1027+74 was detected above 1\,TeV with the LAT, also outside flares \citep{2025ApJ...991L...8P}.

The LAT observes the whole sky every three hours, so it records photons in every state of a source. In this paper, \textit{hard photons} are photons with an energy above 20\,GeV; the term refers to the photon energy and not to the shape of the spectrum. The \textit{GeV flux} is the photon flux between 0.1 and 100\,GeV. Several recent searches have used this continuous coverage to find VHE emitters among high-synchrotron-peaked BL Lacs \citep{2026ApJS..282...35A}, misaligned jets \citep{2026JHEAp..4900454T}, AGN at high Galactic latitude \citep{2025arXiv250608497N} and Compton-dominated blazars \citep{Naseef2026}. \citet{Naseef2026} found that 24 of 47 VHE photons from Compton-dominated blazars arrived during flaring periods and 23 during quiescence, and concluded that VHE emission is not tied only to flares. \citet{2026ApJS..282...35A} reached a similar conclusion for BL Lacs.

A fraction of this kind needs a reference value. A source spends most of its time in quiescence, so many of its hard photons can arrive in quiescence simply because this state lasts longer. During a flare, on the other hand, the GeV flux is higher. If the spectrum keeps its shape, the number of photons above 20\,GeV then rises by the same factor, so more of them are expected in flares without any spectral change. The fraction of hard photons that arrive in flares therefore depends on how long the flares last and how bright they are. We ask whether this fraction is larger or smaller than expected if the hard-photon rate follows the GeV flux. This needs (i) flares defined from the GeV light curve before the hard photons are looked at, (ii) the LAT exposure in each time bin, and (iii) a stated null hypothesis.

In this paper we carry out this test for FSRQs. We lower the energy threshold from 100\,GeV to 20\,GeV, which gives 2191 photons instead of 41 for the same sources. This threshold is still close to the energy at which absorption by the BLR begins: for a head-on collision with a Ly$\alpha$ photon, pair production starts at 25.6\,GeV in the source frame. Section~\ref{sec:sample} describes the sample, Section~\ref{sec:data} the data reduction, and Section~\ref{sec:method} the flare definition and the statistical tests. Results are given in Section~\ref{sec:results}, the BLR constraints in Section~\ref{sec:blr}, and their interpretation in Section~\ref{sec:discussion}. Section~\ref{sec:summary} summarises the findings.

\section{Sample}\label{sec:sample}

We started from the fourth catalog of hard Fermi-LAT sources \citep[4FHL;][]{Acero2026_4FHL}, which lists 673 sources detected between 50\,GeV and 2\,TeV in 16 years of LAT data (2008 August 4 to 2024 August 30). FSRQs have soft spectra above 50\,GeV and are rare in the catalog, where BL Lacs make up 75\% of the sources. 4FHL contains 29 FSRQs (8 identified, \texttt{FSRQ}, and 21 associated, \texttt{fsrq}), against 10 in the previous catalog at these energies \citep[2FHL;][]{2FHL}. We merged this list with Table~2 of \citet{Naseef2026}, which gives 35 Compton-dominated blazars with at least one photon above 100\,GeV. These include BL Lacs and blazars of uncertain type as well as FSRQs. We matched the two lists by 4FGL name and then by position, and obtained 47 different sources. From this list we selected a main sample of FSRQs and a comparison sample, both restricted to 4FHL sources as described below.

We replaced three catalog redshifts with values from optical spectroscopy: $z=0.991$ for PKS\,0346$-$27 \citep{Angioni2019}, for which 4FHL gives 0.176; $z=1.715$ for PKS\,0215+015 \citep{Foltz1987}; and $z=1.11$ for PKS\,0426$-$380, in agreement with the 1.105 measured by \citet{Sbarufatti2005}. We excluded the gravitationally lensed blazar B2\,0218+357, whose two images, delayed by about 11.5 days, are not resolved by the LAT and blend in its light curve, and PKS\,1351+021, which is one of the 4FHL sources with no counterpart in earlier LAT catalogs \citep{Acero2026_4FHL} and therefore has no light curve in the repository used below. This leaves 27 of the 29 4FHL FSRQs, 16 of which are also in Table~2 of \citet{Naseef2026}. Of the 18 sources from \citet{Naseef2026} that are not 4FHL FSRQs, eight are in 4FHL as BL Lacs or blazars of uncertain type and form the comparison sample described below. The other ten (eight FSRQs, one BL Lac and one blazar of uncertain type) are not in 4FHL. We required every source to be in 4FHL, so that all are significantly detected above 50\,GeV in the same catalog. These ten sources are therefore not in either sample. Section~\ref{sec:choices} reports a check in which the eight FSRQs among them are added.

The main sample contains 27 FSRQs. The comparison sample contains eight Compton-dominated blazars from \citet{Naseef2026} that are classified as BL Lacs or blazars of uncertain type in 4FGL-DR4: PKS\,0903$-$57, PKS\,0426$-$380, PKS\,0537$-$441, S5\,1027+74, 4C\,+01.28, MG2\,J043337+2905, OJ\,014 and SBS\,1646+499. Several of these show broad lines in low states \citep{2011MNRAS.414.2674G,2002A&A...392..407P,2025ApJ...991L...8P}, so they are not a clean BL Lac control. For PKS\,0903$-$57, \citet{Goldoni2024} measured a redshift of 0.262 and classified it as an FSRQ. We use the comparison sample to check whether the result is specific to sources with a bright BLR. The sources are listed in Table~\ref{tab:sample}.

\input{tab_sample}

\section{Data}\label{sec:data}

\subsection{GeV light curves}\label{sec:lcr}

We used the 0.1--100\,GeV photon-flux light curves of the Fermi-LAT Light Curve Repository \citep[LCR;][]{2023ApJS..265...31A}. For each source the LCR provides two versions of the light curve, one with the photon index fixed to the catalog value and one with the index free in each bin. We used the fixed-index version for the flare states and the main test, because the free-index fluxes have larger errors and contain failed fits (Appendix~\ref{app:freeidx}). The free-index version is used for a check (Section~\ref{sec:choices}) and to measure the photon index (Section~\ref{sec:causes}). For bins with a test statistic $\mathrm{TS}<4$ the LCR gives a 95\% upper limit instead of a flux, calculated with a Bayesian profile likelihood \citep{2023ApJS..265...31A}. All sources of both samples have a light curve in the LCR. We used weekly bins when at least half of the weekly bins are detections and monthly bins otherwise. The cadence of each source is given in Table~\ref{tab:sample}. Bins whose LCR fit did not converge are excluded from all steps below; the remaining bins are the good time bins.

\subsection{Hard photons}\label{sec:photons}

We extracted LAT \citep{Atwood_2009} Pass~8 Release~3 \citep{bruel2018} \texttt{SOURCE} class events (\texttt{evclass}=128) between 20\,GeV and 2\,TeV within $3^\circ$ of each source, from 2008 August 4 to 2026 October 27 (MJD 54682.7--61340.0). The events were retrieved from the Space Science Data Center of the Italian Space Agency, which distributes the same LAT photon data as the Fermi Science Support Center. We applied a zenith-angle cut of $105^\circ$ and the standard filter \texttt{DATA\_QUAL>0 \&\& LAT\_CONFIG==1}. We computed the good time intervals with \texttt{gtmktime} from the spacecraft file and this filter only, without the optional cut on the position of the source region. Without that cut the intervals are the same for every source, so we computed them once. The zenith cut is applied to each event, and the exposure of each source is computed separately. As a check, the standard procedure for 3C\,279 gave the same 282 events in the region. The upper limit of 2\,TeV is that of 4FHL and has no effect on the main sample, whose most energetic photon has 231\,GeV (PKS\,1510$-$089; 314\,GeV in the source frame). Above 20\,GeV the 68\% containment radius of the LAT point-spread function for our events (front and back, weighted with our exposure) is $0.12^\circ$ at 20\,GeV and $0.10^\circ$ at 100\,GeV, and the 95\% radius is $0.61^\circ$ and $0.46^\circ$ \citep[computed with \texttt{gtpsf}; see also][]{2021ApJS..256...12A}, so a $3^\circ$ region contains the source and its neighbours with ample margin.

\subsection{Likelihood fit and source probabilities}\label{sec:like}

For each source we fitted an unbinned likelihood model \citep{1996ApJ...461..396M} with the \texttt{P8R3\_SOURCE\_V3} response, using the Fermitools version 2.0.8 \citep{Fermitools2019}. The model contained all 4FGL-DR4 sources \citep{2020ApJS..247...33A,2022ApJS..260...53A,4fgl_dr4} within $5^\circ$. 4FGL describes many of them with curved spectra fitted from 50\,MeV to 1\,TeV. We replaced these with power laws (\texttt{PowerLaw2}, normalised by the integral flux between 20\,GeV and 2\,TeV), because few photons are available above 20\,GeV and they do not constrain curvature. The photon index was set to the 4FHL value where available and to 2.5 otherwise. The normalisation and index of the target were free, as were the normalisations of sources within $1^\circ$ and of the Galactic (\texttt{gll\_iem\_v07}) and isotropic (\texttt{iso\_P8R3\_SOURCE\_V3\_v1}) diffuse components \citep{2016ApJS..223...26A}. All other sources, including those between $3^\circ$ and $5^\circ$, were fixed at fluxes derived from their 4FGL-DR4 band fluxes above 10\,GeV. All 35 fits (27 FSRQs and eight comparison blazars) converged, with target TS between 72 and 2750.

The probability that an event comes from the target depends on the fluxes of all sources in the region, so the likelihood fit must come first. We then ran \texttt{gtsrcprob} with the fitted model to compute this probability, $P_{\rm src}$, for every event, and kept photons with $P_{\rm src}\ge0.9$. The same threshold is used in the LAT catalog of gamma-ray bursts \citep{Ajello2019_GRB}. A stricter cut would remove more background but also more source photons. The result does not depend on this choice: moving the cut from 0.8 to 0.95 changes the main ratio by less than 0.01 (Table~\ref{tab:choices}). Above 100\,GeV, our counts with our own cuts agree exactly with those of \citet{Naseef2026} for 18 of the 24 sources in common, and the energies of the common photons agree to 0.01\,GeV, so the photons common to both lists are the same events. \citet{Naseef2026} used \texttt{SOURCEVETO} events, $P_{\rm src}\ge0.95$, energies up to 1\,TeV, data up to 2026 April 7 and a source model based on the 16-year LAT source list. With these cuts applied to our events, 16 of the 24 counts agree. The remaining differences come from the source model. The probability of an event depends on the model, so the same photon can pass the cut in one analysis and fail it in the other. About ten photons with a probability of at least 0.95 in their model most likely have 0.40--0.93 in ours, and two photons with at least 0.95 in ours are not in their table.

\subsection{Exposure per light-curve bin}\label{sec:expo}

For each light-curve bin we computed the LAT exposure at the source position with \texttt{gtexposure}, between 20\,GeV and 2\,TeV. The exposure is the effective area multiplied by the observing time. The effective area changes with photon energy, so \texttt{gtexposure} averages it over an assumed spectrum, for which we used the fitted power law of the source (Section~\ref{sec:like}). The timing tests compare bins of the same source. If another spectrum changes the exposure of all bins by the same factor, this factor cancels. To check this we repeated the calculation with photon indices of 2.0 and 3.0. The exposures of a source changed by between $-0.6$ and $+1.7$\%, almost equally in all its bins (scatter below 1\%), and the main result, the stacked ratio $R$ defined in Section~\ref{sec:nulls}, did not change ($R=1.114$). \texttt{gtexposure} does not apply the $105^\circ$ zenith cut of the event selection. Correcting each bin for the time the source spent beyond this angle changes $R$ from 1.114 to 1.113. Bins with zero exposure (spacecraft gaps) are dropped.

\section{Method}\label{sec:method}

All choices in this section, including the flare definition, the two null hypotheses and which of them is the main test, were fixed before the arrival times of the hard photons were compared with the light curves. While examining the light curves, and still before using the hard photons, we made two changes. First, bins with only an upper limit that lie inside a flare block were at first counted as flare bins; we now count them as quiet. Second, we added the local baseline of Section~\ref{sec:states} as a second test, because with the global baseline seven sources had a single flare longer than 600 days. Checks that we added after the main result was known are marked as such.

\subsection{Activity states}\label{sec:states}

We segmented each light curve into Bayesian blocks \citep{Scargle2013}, using the detected bins and a false-positive rate $p_0=0.05$. The global baseline flux $\fb$ is the median flux of all bins of the light curve. A bin with only an upper limit enters with half of that limit. Its true flux is unknown but lies most likely between zero and the limit, and we chose the middle of this range. This choice affects the size of the result, and we test other choices, including zero and the full limit, in Section~\ref{sec:choices}. A block is a flare if its flux exceeds $K\fb$ and also lies more than $3\sigma$ above $\fb$. The block flux is the inverse-variance weighted mean of its detected bins, and $\sigma$ is its error. We chose $K=2$, so that a flare is at least twice as bright as the typical state of the source, and we also test $K=1.5$ and $K=3$. All bins in a flare block are flare bins, and all other bins are quiet. Bins with only an upper limit are quiet even when they fall inside a flare block, because a non-detection cannot be part of a flare.

A global baseline treats a source that stays bright for years as flaring throughout. To separate short flares from long high states, we also used a local baseline. For each bin, $\fb$ is then the median flux of the bins within 182.5 days before and after it, a window of 365 days. For bins closer than 182.5 days to the start or end of the light curve, part of this window has no data, and the median uses only the bins that exist. At the first and last bin the window is therefore half as long. The conditions for a flare are the same as before, with the local $\fb$ in place of the global one. A local flare is bright compared with the surrounding year, but not necessarily compared with the whole light curve: a rise by more than a factor of 2 within a faint year counts as a local flare even if it would not be a flare with the global baseline.

\subsection{Null hypotheses and the ratio $R$}\label{sec:nulls}

Each source has $N$ hard photons, and we count how many of them fall in flare bins. We compare this number with two predictions. Let bin $i$ have exposure $\epsilon_i$ (above 20\,GeV) and GeV flux $F_i$, with half the upper limit used for undetected bins.

\textit{Null A}: the hard-photon rate is constant in time, so photons fall into bins in proportion to exposure. The probability that a photon lands in a flare bin is
\begin{equation}
p_A=\frac{\sum_{i\in{\rm flare}}\epsilon_i}{\sum_i\epsilon_i}.
\end{equation}

\textit{Null B}: the hard-photon rate is proportional to the GeV flux, so photons fall into bins in proportion to exposure times flux,
\begin{equation}
p_B=\frac{\sum_{i\in{\rm flare}}\epsilon_iF_i}{\sum_i\epsilon_iF_i}.
\end{equation}
Null B describes a source whose spectrum keeps the same shape while its brightness changes. It is our main test. More photons in flares than Null B predicts means that the emission above 20\,GeV rises more than the GeV flux, that is, the spectrum hardens. Fewer photons means that the hard emission varies less than the GeV flux. Null A is only a reference: rejecting it shows that hard photons follow the GeV activity in some way.

\begin{figure*}
\centering
\includegraphics[width=0.9\textwidth]{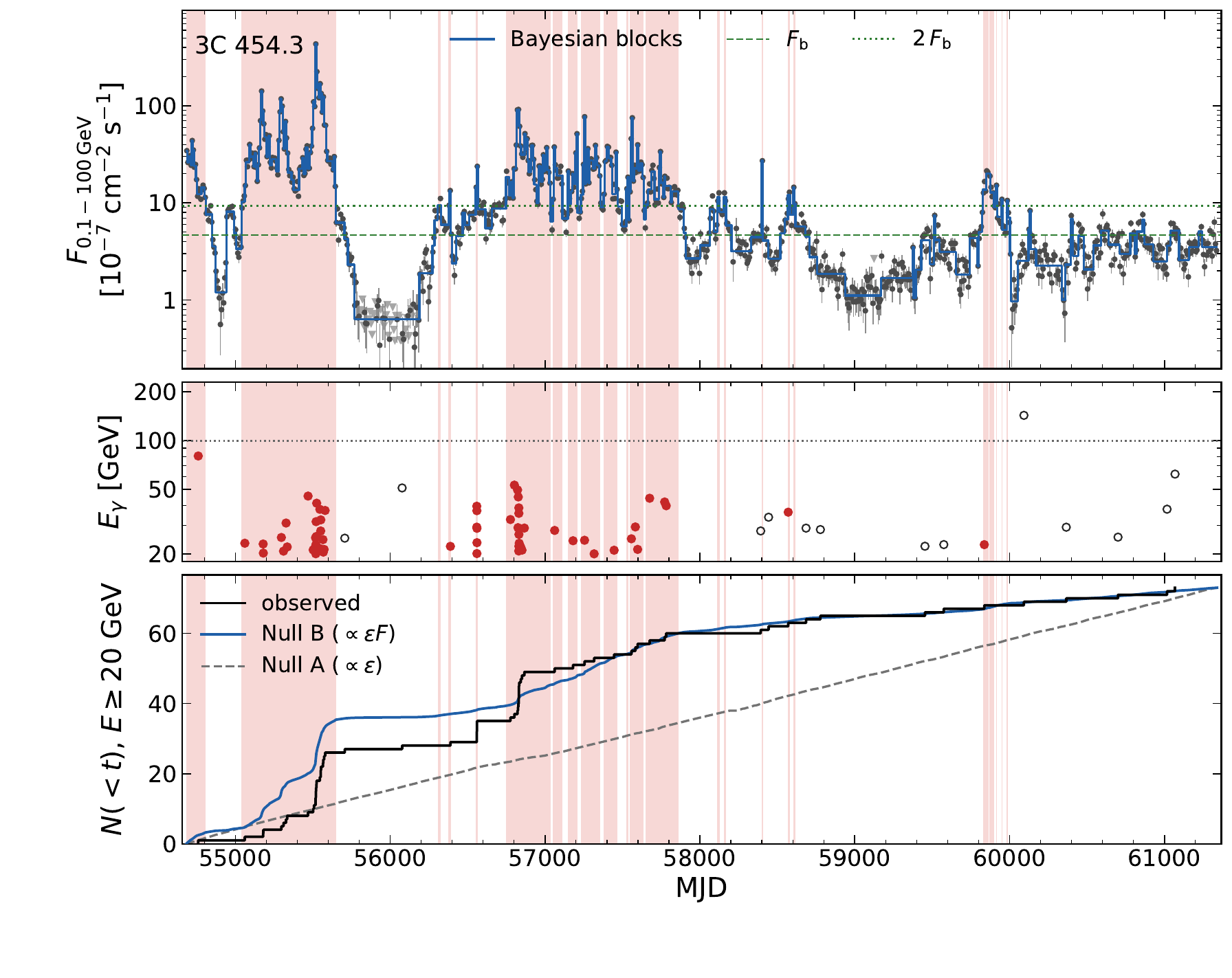}
\caption{The method applied to 3C\,454.3, a source with a modest excess: 60 of its 73 hard photons fall in flare bins, against 56.1 expected under Null B and 20.0 under Null A. The ratio is 1.07, and the excess has a binomial significance of $z_B=1.1$ (Section~\ref{sec:nulls}). Top: weekly 0.1--100\,GeV photon flux from the LCR (points; triangles are upper limits), Bayesian blocks (solid blue), baseline $F_{\rm b}$ (dashed green) and the flare threshold $2F_{\rm b}$ (dotted green). Shaded intervals are flare bins (global baseline, $K=2$; Section~\ref{sec:states}). Middle: energy and arrival time of each photon above 20\,GeV with $P_{\rm src}\ge0.9$; filled symbols fall in flare bins and open symbols in quiet bins. The dotted line marks 100\,GeV. Bottom: cumulative number of these photons (black), with the expectation under Null B (exposure times GeV flux, solid) and Null A (exposure only, dashed). Null B rises steeply inside flares; Null A does not. In this source the 2009--2010 flares give fewer hard photons than Null B, and the 2014--2016 flares give more; the test uses only the total over all flare bins.}
\label{fig:method}
\end{figure*}

Under either null, each photon of a source independently falls in a flare bin with the same probability $p$. For a fixed number of photons $N$, the number in flare bins therefore follows a binomial distribution with $N$ trials and probability $p$. To combine the sources, let source $s$ have $N_s$ hard photons, of which $n_s$ fall in flare bins, and let $p_{B,s}$ be its Null~B probability. The observed and expected numbers of flare photons in the sample are
\begin{equation}
N_{\rm obs}=\sum_sn_s,\qquad N_{\rm exp}=\sum_sN_s\,p_{B,s},
\end{equation}
and we define the stacked ratio
\begin{equation}
R=\frac{N_{\rm obs}}{N_{\rm exp}}.
\end{equation}
$R=1$ if the hard photons follow the GeV flux, and $R>1$ if flares contain an excess of hard photons. All values of $R$ below refer to Null~B. The binomial significance of the excess is
\begin{equation}
z=\frac{N_{\rm obs}-N_{\rm exp}}{\sqrt{\sum_sN_s\,p_{B,s}(1-p_{B,s})}},
\end{equation}
and we checked it by drawing $10^5$ sets of binomial counts. For a single source we write the same quantity as $z_B$. Sources without flare bins have $p_B=0$ and add nothing to $N_{\rm obs}$, $N_{\rm exp}$ or $z$. Figure~\ref{fig:method} shows the flare states, the hard photons and the two predictions for 3C\,454.3.

\subsection{Overdispersion, sign test and bootstrap}\label{sec:checks}

\textit{Overdispersion.} The binomial distribution assumes that the photon rate follows the light curve exactly. In practice the GeV flux of a bin is only a proxy for the hard-photon rate, and the hard spectrum may change from one block to the next. Both effects make the counts scatter more than the binomial distribution allows. We measured this extra scatter from the data. For each Bayesian block $j$ in which Null B predicts $\mu_j\ge1$ photons, we compared $\mu_j$ with the observed number $m_j$ and formed $\chi^2=\sum_j(m_j-\mu_j)^2/\mu_j$. The overdispersion factor is $\phi=\chi^2/(n_{\rm blocks}-n_{\rm sources})$. Here $n_{\rm blocks}$ is the number of blocks used and $n_{\rm sources}=25$ is the number of sources with flare bins; one degree of freedom is lost per source because the predictions of each source are normalised to its total number of photons. We quote $z_\phi=z/\sqrt{\phi}$ as the corrected significance. The correction is conservative, because a real difference between flares and quiescence also raises $\chi^2$ and is then partly removed with the noise.

\textit{Sign test.} We count the sources with more flare photons than expected (an excess, $n_s>N_sp_{B,s}$) and those with fewer (a deficit). For each source the binomial distribution gives the probability of an excess if Null B is true. This probability is close to, but not exactly, 1/2, and we use the exact values. The test then gives the chance of finding at least the observed number of sources with an excess. It uses only the sign of the deviation in each source, so it does not depend on the value of $\phi$.

\textit{Source bootstrap.} The significance $z$ describes the photons of this sample. To learn how much $R$ would change for another set of FSRQs, we drew 27 sources from the sample at random, with replacement, and recalculated $R$. We repeated this $2\times10^4$ times and quote the central 95\% of the resampled ratios as the interval of $R$. This interval includes the differences between sources, and we use it as our main measure of uncertainty. We also recalculated $R$ with each source left out in turn.

\subsection{Simulations and the measurement bias}\label{sec:simdef}

We use two kinds of simulation, described in Appendix~\ref{app:sims}. In the \textit{photon simulations} we keep the measured light curves and flare bins and draw only the hard photons. They test the statistical method. In the \textit{end-to-end simulations} we start from an assumed true light curve, simulate its measurement (flux errors, detections and upper limits), find the flares again, and draw the hard photons from the true light curve. They also include the errors made in measuring the light curve.

These errors matter. A faint bin is detected more easily when its flux fluctuates upwards, and half the upper limit is not the true flux of an undetected bin. In both cases the flux assigned to faint bins is on average too high. Null B then puts too many of the predicted photons in quiet bins and too few in flare bins, and $R$ exceeds 1 even if the spectrum does not change. We call this the measurement bias. Its size is $R_{\rm sim}$, the mean ratio in end-to-end simulations without hardening, and we define the corrected ratio $R_{\rm corr}=R/R_{\rm sim}$.

\section{Timing results}\label{sec:results}

\subsection{Main test}\label{sec:main}

With the global baseline, 1421 of the 2191 hard photons from the 27 FSRQs fall in flare bins (Table~\ref{tab:stack}). Under Null A, which accounts only for exposure, 500 are expected. The observed count is 2.84 times larger, so hard photons arrive preferentially when the GeV flux is high. To test whether this goes beyond the increase of the GeV flux itself, we compare with Null B, which predicts 1276 photons. The stacked ratio is $R=1.114$, an excess of 11\%. For the photons of this sample the binomial significance is $z=+7.4$, or $z_\phi=+4.5$ after correction for the measured overdispersion ($\phi=2.69$).

\begin{figure}
\centering
\includegraphics[width=\columnwidth]{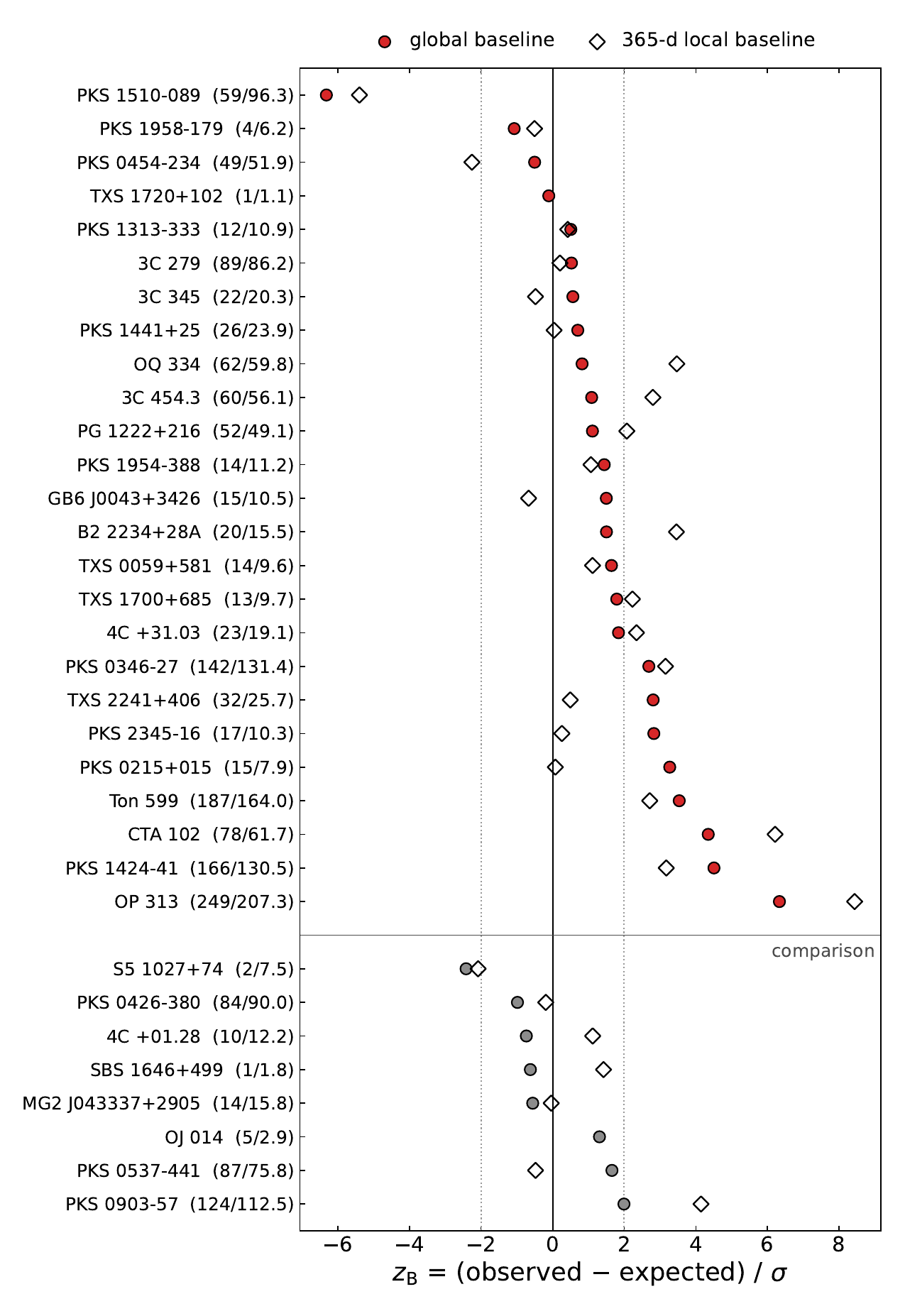}
\caption{Deviation of the observed number of flare photons ($E\ge20$\,GeV, $P_{\rm src}\ge0.9$) from the Null B expectation, $z_B=(n-Np_B)/\sqrt{Np_B(1-p_B)}$, for each source, where $N$ is the number of photons of the source, $n$ the number in flare bins and $p_B$ the Null B probability of a flare bin. Positive values mean more hard photons in flares than the GeV flux predicts. Filled red circles: FSRQs with the global baseline; filled grey circles: comparison blazars with the global baseline; open diamonds: 365-day local baseline (both with $K=2$). The numbers in parentheses after each name give observed/expected for the global baseline. FSRQs are listed above the horizontal line and comparison blazars below it. Dotted vertical lines mark $z_B=\pm2$. Within each sample, rows are ordered by the global $z_B$, from the most negative at the top. These per-source values are not corrected for overdispersion. 4C\,+55.17 and TXS\,0800$-$034 have no flare bins and are not shown; TXS\,1720+102 and OJ\,014 have no flare bins with the local baseline and have no diamond.}
\label{fig:zb}
\end{figure}

To see how widely the excess is shared, we compared the observed and expected counts of each FSRQ (Figure~\ref{fig:zb}). Of the 25 sources with flare bins, 21 show an excess and 4 show a deficit.\footnote{The other two sources, 4C\,+55.17 and TXS\,0800$-$034, each have two Bayesian blocks. In each source one block lies more than $3\sigma$ above the baseline, but the brightest blocks reach only 1.09 and 1.36 times the baseline, below the factor of 2 required for a flare.} If Null B were true, 21 or more sources would show an excess with a probability of $3.2\times10^{-4}$ ($4.6\times10^{-4}$ if every source had a probability of exactly 1/2). This probability does not include the measurement bias (Section~\ref{sec:simdef}). In 500 end-to-end simulations without hardening, 16.7 of the 25 sources show an excess on average, and 21 or more do so in 4.4\% of the simulations. The sign test alone is therefore weak evidence. Most FSRQs lie between $z_B=0$ and $+3$, and PKS\,1510$-$089 is the only large deficit (Section~\ref{sec:1510}).

The sign test gives each source equal weight, while in $R$ the sources with many photons count more. The source bootstrap shows how much $R$ depends on which sources are in the sample. The 95\% interval of $R$ is 1.01--1.19, and about 2\% of the resampled ratios are at or below 1, which corresponds to about $2\sigma$ (one-sided Gaussian).

We also checked whether a single source produces the excess. Without OP\,313, which has the largest excess in number of photons ($n_s-N_sp_{B,s}=42$), $R$ falls from 1.114 to 1.097. Its bootstrap interval is then 0.98--1.19, with 4.6\% of the resampled ratios at or below 1. Leaving out any other single source gives $R$ between 1.096 and 1.155.

$R$ stays above 1 in all these cases, but it must be compared with the value expected without hardening, which is not exactly 1. The end-to-end simulations give $R_{\rm sim}=1.030$ (95\% range 1.003--1.057), so the measurement bias alone produces an apparent excess of about 3\%. None of the 500 simulated ratios reaches 1.114. The corrected ratio is $R_{\rm corr}=1.114/1.030=1.08$, with a 95\% bootstrap interval of 0.98--1.16. In 5.5\% of the resamples $R_{\rm corr}$ is at or below 1, which corresponds to about $1.6\sigma$. The estimated excess for FSRQs like those in our sample is therefore about 8\%, but the interval also allows no excess.

\subsection{Flares relative to the surrounding year}\label{sec:local}

A source can stay above its global baseline for years. To test whether the excess remains when flares are defined relative to the surrounding year, we repeated the analysis with the local baseline (Section~\ref{sec:states}). Now 746 hard photons fall in flare bins, against 589 expected under Null B. This gives $R=1.27$, with a 95\% bootstrap interval of 1.02--1.48 and $z_\phi=+4.9$. Without OP\,313, $R$ falls to 1.19, with 5.6\% of the resampled ratios at or below 1.

Of the 24 FSRQs with local flare bins, 19 show an excess and 5 show a deficit. Under Null B, 19 or more would do so with a probability of $3.0\times10^{-3}$. In the end-to-end simulations without hardening, 13.1 sources show an excess on average, and only one of the 500 simulations (0.2\%) has 19 or more.

The measurement bias is smaller for this baseline, $R_{\rm sim}=1.021$ (95\% range 0.959--1.084; the largest simulated ratio is 1.115). The corrected ratio is $R_{\rm corr}=1.24$, with a 95\% bootstrap interval of 0.99--1.45, and 2.9\% of the resamples have $R_{\rm corr}\le1$ (about $1.9\sigma$). The excess is therefore not produced by long high states alone. For flares that stand out from the surrounding year it is estimated at 24\%, although here too the interval just includes no excess.

\begin{deluxetable*}{llccccccc}
\tablecaption{Stacked test of whether hard photons follow the GeV flux: number of photons with $E\ge20$\,GeV and $P_{\rm src}\ge0.9$ that fall in flare bins, compared with the number expected if the hard-photon rate were proportional to the GeV flux (Null B).\label{tab:stack}}
\tablehead{\colhead{Sample} & \colhead{Baseline} & \colhead{$N$} & \colhead{$N_{\rm obs}$} & \colhead{$N_{\rm exp}$} & \colhead{$R$} & \colhead{$z_\phi$} & \colhead{Sign test} & \colhead{95\% interval of $R$}}
\startdata
FSRQ & global & 2191 & 1421 & 1276 & 1.11 & +4.5 & 21/4 & 1.01--1.19 \\
FSRQ & local (365 d) & 2191 & 746 & 589 & 1.27 & +4.9 & 19/5 & 1.02--1.48 \\
Comparison & global & 673 & 327 & 318 & 1.03 & +0.6 & 3/5 & 0.85--1.11 \\
Comparison & local (365 d) & 673 & 137 & 115 & 1.19 & +2.0 & 3/4 & 0.76--1.35 \\
\enddata
\tablecomments{Baseline: global, flares defined against the median flux of the whole light curve; local (365\,d), against the median within a 365-day window (Section~\ref{sec:states}). In both cases a flare block exceeds twice the baseline and lies $3\sigma$ above it. $N$: all photons of the sample in good time bins. $N_{\rm obs}$: photons in flare bins. $N_{\rm exp}$: number expected under Null B. $R=N_{\rm obs}/N_{\rm exp}$; values above 1 mean more hard photons in flares than the GeV flux predicts. The measurement bias (Section~\ref{sec:simdef}) is not removed from $R$. $z_\phi$: binomial significance of the stacked excess divided by the square root of the overdispersion factor (Section~\ref{sec:checks}); $\phi$ is measured on Bayesian blocks under Null B and does not depend on the flare labels, so it is the same for both baselines: 2.69 for the FSRQs and 1.40 for the comparison blazars. Sign test: number of sources with an excess / with a deficit (one-sided probabilities in the text). 95\% interval of $R$: from the source bootstrap. Under Null A (rate proportional to exposure only) the FSRQ flare bins would contain 500 photons with the global baseline (ratio 2.84).}
\end{deluxetable*}

\subsection{Dependence on analysis choices}\label{sec:choices}

We now change one analysis choice at a time and recalculate the stacked ratio $R$, always with the global baseline and Null B. Table~\ref{tab:choices} gives the results and marks the checks that we added after the main result was known. $R$ stays between 1.05 and 1.17 in every case. The main points are as follows; further details are in Appendix~\ref{app:checks}.

\textit{Photon selection and flare definition.} Changing the cut on the source probability $P_{\rm src}$, the false-positive rate $p_0$ of the Bayesian blocks, or the significance required for a flare block changes $R$ by less than 0.01. We also replaced the cut by a weight: all events with a source probability were kept, each counted as $P_{\rm src}$ photons in $N_{\rm obs}$ and in $N_{\rm exp}$. This gives $R=1.08$. Events with low $P_{\rm src}$ are mostly background, which follows the exposure and not the source, so they pull $R$ towards lower values. \texttt{SOURCEVETO} events (\texttt{evclass}=2048), which contain fewer misclassified cosmic rays, give $R=1.11$.

\begin{figure}
\centering
\includegraphics[width=\columnwidth]{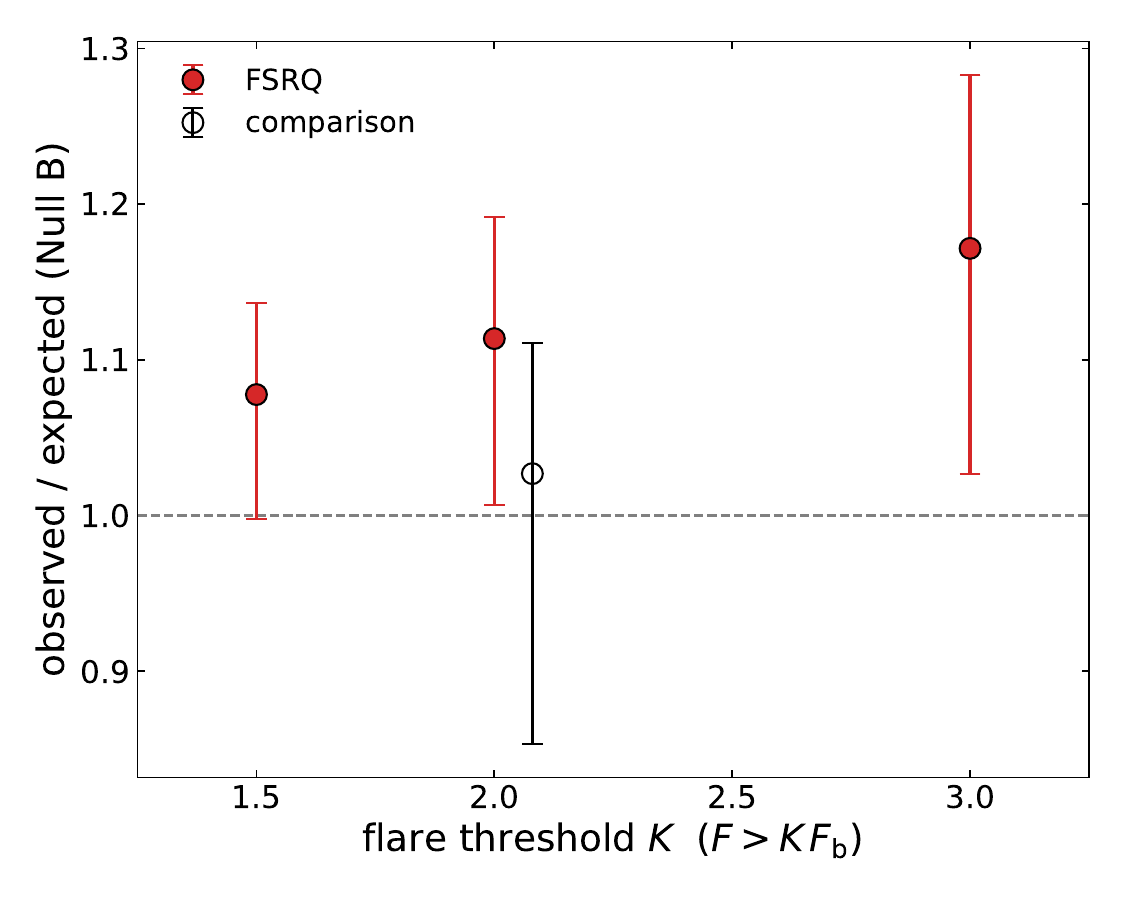}
\caption{Stacked ratio $R$ of observed to expected (Null B) flare photons ($E\ge20$\,GeV, $P_{\rm src}\ge0.9$) as a function of the flare threshold $K$, for the 27 FSRQs with the global baseline. A block is a flare if its flux exceeds $K$ times the baseline and lies $3\sigma$ above it; a ratio above 1 means more hard photons in flares than the GeV flux predicts. Error bars are 95\% intervals from a source bootstrap. The open symbol is the comparison sample at $K=2$, shifted slightly in $K$ for clarity.}
\label{fig:ktrend}
\end{figure}

\textit{Strength of the flares.} $R$ rises with the flare threshold: 1.08 for $K=1.5$, 1.11 for $K=2$ and 1.17 for $K=3$ (Figure~\ref{fig:ktrend}). These values are not independent, because every bin that is a flare at $K=3$ is also a flare at lower $K$. After the main result was known we therefore divided the bins into three groups that do not overlap: strong flares (flare bins at $K=3$), weaker flares (flare bins at $K=1.5$ but not at $K=3$), and bins that are quiet at $K=1.5$. The strong flares contain 1202 photons against 1026 expected ($R=1.17$), the weaker flares 337 against 402 ($R=0.84$), and the quiet bins 652 against 763 ($R=0.85$). Null B fixes the total number of photons of each source, so an excess in one group must be balanced by a deficit in the others. What matters is the comparison between the groups: the weaker flares behave like the quiet bins, and the excess comes from the strong flares. The ratio of strong to weaker flares is 1.40 (95\% interval 1.07--2.00), and 0.6\% of the bootstrap samples show no increase.

\textit{Contribution of the brightest sources.} The lowest significance after leaving out one source is $z_\phi=+3.4$ (without OP\,313). Four sources have the largest excess in number of photons: OP\,313, PKS\,1424$-$41, Ton\,599 and CTA\,102. Without all four, $R=1.040$ and $z_\phi\approx1.2$, which is within the range produced by the measurement bias alone (1.003--1.057). The excess thus rests mostly on these four bright sources.

\textit{Photons that also helped to select the sample or define the flares.} Three groups of photons could favour an excess because they were used before our test. (i) Sixteen of the 27 FSRQs are also in the list of \citet{Naseef2026}, which requires a photon above 100\,GeV. Without photons above 100\,GeV, $R=1.117$. (ii) 4FHL selected its sources with photons above 50\,GeV detected before 2024 August 30. The photons that 4FHL could not have used, those below 50\,GeV and all later ones, give $R=1.107$ (bootstrap interval 1.02--1.18). The photons that it could have used show almost no excess ($R=1.025$), so the selection does not create the result. The photons after 2024 August 30 alone give $R=1.02$ (287 of 345 in flare bins, against 280.1 expected). $R$ cannot be compared directly with the value for the whole period, and we examine these photons further in Section~\ref{sec:energy}. (iii) Photons between 20 and 100\,GeV are part of the data from which the LCR flux of their own bin is measured, and could lift that bin into a flare. After removing their contribution from the light curves and finding the flares again, $R=1.117$.

\textit{Fixed photon index.} The LCR fluxes we use assume a constant photon index. If the spectrum hardens in a flare, the fixed-index fit overestimates the flare flux, Null B predicts too many flare photons, and $R$ is too low. With the fluxes from the LCR fits with a free index, $R=1.146$. We used a free-index flux only where that fit is reliable, which mainly requires $\mathrm{TS}\ge25$ (all conditions are listed in Appendix~\ref{app:freeidx}). The fixed-index test is therefore conservative in this respect.

\textit{FSRQs not in 4FHL.} Adding the eight FSRQs of \citet{Naseef2026} that are not in 4FHL gives $R=1.118$.

\textit{Faint bins.} The result is most sensitive to the treatment of faint bins, because the true flux of a bin with only an upper limit is unknown. In the main test such a bin enters Null B with half its limit. Using the full limit gives $R=1.153$. Using zero flux gives 1.071, and removing these bins together with their photons gives 1.078. Removing the detections with $\mathrm{TS}<9$ gives 1.105, and keeping only detections with $\mathrm{TS}\ge25$ gives 1.047. Three smaller changes to the upper limits all give 1.112--1.113: capping each limit at the baseline flux, removing the two limits larger than three times the baseline, or counting upper-limit bins inside a flare block as flare bins. The excess has the same sign in every case (19 to 22 of the 25 sources, $z_\phi\ge2.4$), but the upper limits decide part of its size. When they are given zero flux or removed, or when only detections with $\mathrm{TS}\ge25$ are kept, 5--11\% of the bootstrap ratios are at or below 1.

These tests cannot say which treatment is right, because removing faint bins removes real signal together with bias. The simulations give the size of the bias. In the extreme case in which every upper-limit bin has zero true flux, the photon simulations give $R=1.040$ without hardening, about a third of the observed excess; this is an upper bound for the effect of the upper limits. A more realistic value is one tenth of the limit, because the upper-limit bins contain 19 photons where about 80 are expected with half limits. It gives $R=1.031$. The end-to-end simulations include both the upper limits and the faint detections and give $R_{\rm sim}=1.030$, about a quarter of the excess. This is the value we use for the correction in Section~\ref{sec:main}.

\begin{deluxetable*}{lccc}
\tablecaption{Stacked ratio $R$ under Null B for the FSRQs with the global baseline, when one analysis choice at a time is changed from the main test.\label{tab:choices}}
\tablehead{\colhead{Change} & \colhead{$N_{\rm obs}$} & \colhead{$N_{\rm exp}$} & \colhead{$R$}}
\startdata
None (main test) & 1421 & 1276.0 & 1.114 \\
$P_{\rm src}\ge0.8$ & 1498 & 1351.1 & 1.109 \\
$P_{\rm src}\ge0.95$ & 1327 & 1195.3 & 1.110 \\
Events weighted by $P_{\rm src}$ & 1559.3 & 1445.6 & 1.079 \\
\texttt{SOURCEVETO} events\tablenotemark{a} & 1365 & 1228.0 & 1.112 \\
$p_0=0.01$ & 1411 & 1264.1 & 1.116 \\
$p_0=0.1$ & 1427 & 1283.2 & 1.112 \\
Flare block $>2\sigma$ & 1422 & 1276.6 & 1.114 \\
Flare block $>5\sigma$ & 1400 & 1261.8 & 1.110 \\
$K=1.5$ & 1539 & 1428.1 & 1.078 \\
$K=3$ & 1202 & 1026.0 & 1.172 \\
Photons below 100\,GeV only\tablenotemark{a} & 1401 & 1254.4 & 1.117 \\
20--100\,GeV photons removed from the LCR flux\tablenotemark{a} & 1407 & 1259.7 & 1.117 \\
Free-index LCR fluxes in Null B\tablenotemark{a} & 1421 & 1240.2 & 1.146 \\
Eight FSRQs not in 4FHL added\tablenotemark{a} & 1466 & 1310.8 & 1.118 \\
Photons not used by 4FHL\tablenotemark{a} & 1298 & 1172.6 & 1.107 \\
Upper-limit bins at the full limit\tablenotemark{a} & 1421 & 1233.0 & 1.153 \\
Upper-limit bins at zero flux\tablenotemark{a} & 1421 & 1327.2 & 1.071 \\
Upper-limit bins and their photons removed\tablenotemark{a} & 1421 & 1317.6 & 1.078 \\
Detections with TS~$<9$ removed\tablenotemark{a} & 1421 & 1285.8 & 1.105 \\
Only detections with TS~$\ge25$\tablenotemark{a} & 1417 & 1353.0 & 1.047 \\
Exposure corrected for the zenith cut\tablenotemark{a} & 1421 & 1277.2 & 1.113 \\
Exposure for photon index 2.0\tablenotemark{a} & 1421 & 1275.9 & 1.114 \\
Exposure for photon index 3.0\tablenotemark{a} & 1421 & 1276.0 & 1.114 \\
\enddata
\tablenotetext{a}{Check added after the main result was known.}
\tablecomments{Main test: 27 FSRQs, $E\ge20$\,GeV, $P_{\rm src}\ge0.9$, Bayesian-block false-positive rate $p_0=0.05$, flare blocks above $K=2$ times the baseline and $3\sigma$ above it, fixed-index LCR fluxes, \texttt{SOURCE} events. $N_{\rm obs}$ and $N_{\rm exp}$: observed and expected number of photons in flare bins; $R=N_{\rm obs}/N_{\rm exp}$. Free-index fluxes replace the fixed-index fluxes only in the bins where the free fit is reliable, and the flare bins are unchanged. Photons not used by 4FHL are those below 50\,GeV and all photons after 2024 August 30.}
\end{deluxetable*}

\subsection{Dependence on photon energy}\label{sec:energy}

The photons that 4FHL could have used, which lie above 50\,GeV, show almost no excess (Section~\ref{sec:choices}). We therefore measured the excess in bands of photon energy. This analysis was not planned before the main result was known.

\textit{The flare factor $k$.} $R$ cannot be compared directly between energy bands. The largest value it can take is $N/N_{\rm exp}$, reached when all photons arrive in flares, and this maximum depends on which sources contribute to the band. We therefore use a quantity without such a limit. Suppose that, compared with Null B, flare bins contain $k$ times as many hard photons per unit GeV flux and exposure as quiet bins. A photon of source $s$ then falls in a flare bin with probability
\begin{equation}
q_s=\frac{k\,p_{B,s}}{k\,p_{B,s}+1-p_{B,s}}.
\end{equation}
We call $k$ the flare factor. Null B corresponds to $k=1$, and $k>1$ means that the hard photons rise more than the GeV flux in flares. We use one value of $k$ for all sources and find it by maximum likelihood, which gives the condition $\sum_sn_s=\sum_sN_sq_s$. The photon simulations recover the input value of $k$ (Appendix~\ref{app:sims}). For all photons $k=1.49$ (95\% bootstrap interval 1.03--2.15) with the global baseline and 1.48 (1.02--2.01) with the local one. For the strong and weaker flares of Section~\ref{sec:choices}, each compared with the quiet bins, $k=1.55$ and 1.08.

The measurement bias also raises $k$. End-to-end simulations without hardening give a median of $k=1.11$. The bias is almost the same in every energy band (1.10--1.15), and the simulated ratio of $k$ above 50\,GeV to $k$ at 20--30\,GeV is 1.01 (95\% range 0.75--1.37). The measurement bias therefore does not produce a drop of $k$ with energy.

\textit{Photons after the end of 4FHL.} The flare factor also allows a comparison of different periods. This check was added after we had seen $R=1.02$ for the photons after 2024 August 30. We computed $k$ and the Null B probabilities separately before and after this date. With the global baseline $k=1.50$ (1.03--2.11) before and 1.24 (0.65--2.80) after. In simulations with one $k$ in both periods and counts overdispersed by $\phi=2.69$, a difference at least this large, in either direction, occurs in 53\% of cases. With the local baseline the change has the opposite sign, from 1.33 (0.97--1.77) to 1.91 (1.01--2.62). The later photons therefore show no significant change, but they are not an independent confirmation of the excess either. If the excess had disappeared after 2024 August, this test would detect it in only 37\% of cases, and more than half of the later photons (182 of 345) come from OP\,313. Without this source $k=0.84$ after the date with the global baseline and 1.67 with the local one.

\begin{figure*}
\centering
\includegraphics[width=0.9\textwidth]{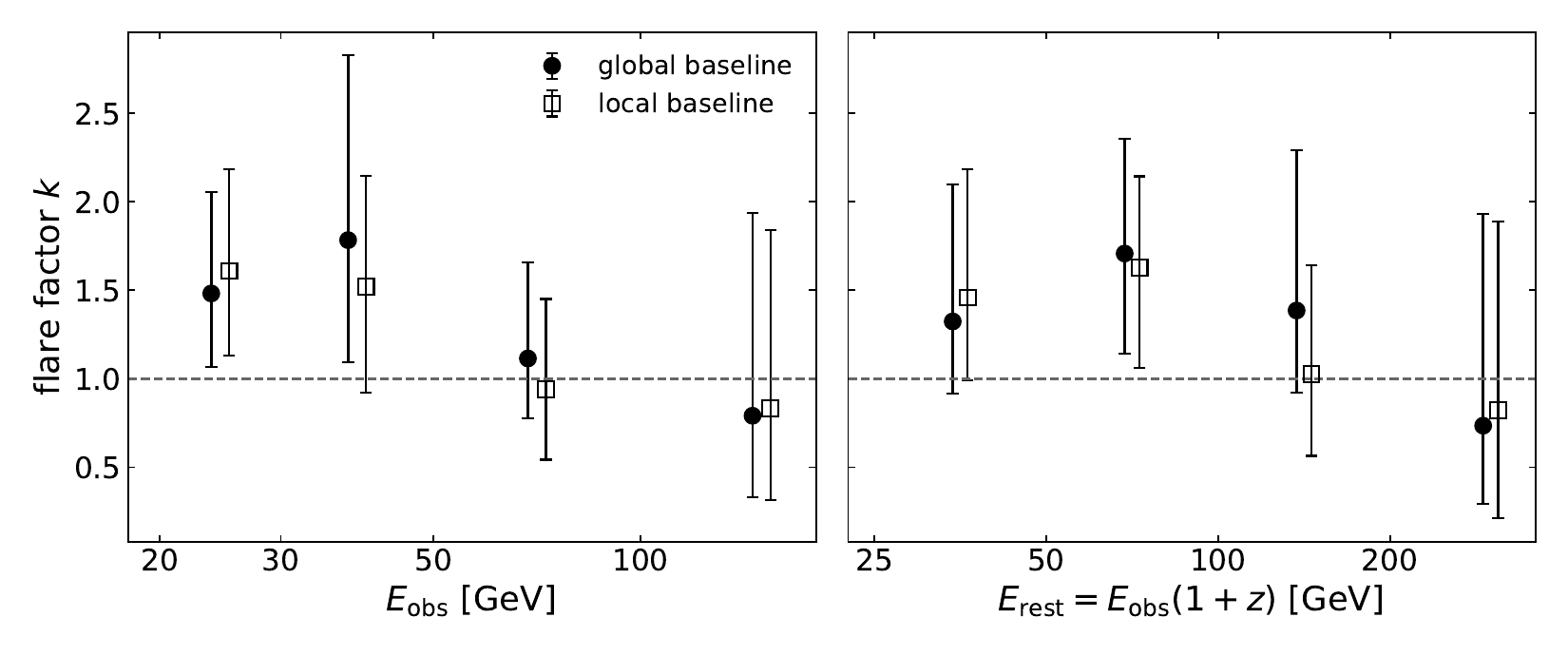}
\caption{Flare factor $k$ (maximum likelihood; Section~\ref{sec:energy}), in bands of observed (left) and source-frame (right) photon energy, for the global (filled circles) and local (open squares) baselines. Error bars are 95\% intervals from a bootstrap over sources. The bands are 20--30, 30--50, 50--100 and $\ge100$\,GeV (observed) and 25--50, 50--100, 100--200 and $\ge200$\,GeV (source frame); the highest band is open and is plotted at 1.5 times its lower edge. Points are near the geometric band centres, not at the mean photon energy, with the global and local points shifted slightly apart for clarity. The dashed line is Null B ($k=1$).}
\label{fig:kenergy}
\end{figure*}

\textit{Result in the observed frame.} Figure~\ref{fig:kenergy} and Table~\ref{tab:energy} give $k$ in each band. With the global baseline, $k=1.48$ at 20--30\,GeV and 1.78 at 30--50\,GeV. At higher energies it is consistent with 1: $k=1.11$ at 50--100\,GeV and 0.79 above 100\,GeV. All photons above 50\,GeV together give $k=1.06$ (0.69--1.67) with the global baseline and 0.92 (0.53--1.48) with the local one. The interval for the global baseline still includes 1.49, the value of all photons, so a smaller excess above 50\,GeV is suggested but not established.

\textit{Significance of the drop.} We tested whether $k$ is lower above 50\,GeV than at 20--30\,GeV with a \textit{calibrated bootstrap}. We resampled the sources and recorded how often $k$ was not lower at high energy. We then applied the same procedure to simulated samples that have one $k$ at all energies, and counted how often the simulated samples gave a result at least as extreme as the data. This probability is 0.008 for both baselines. The boundary of 50\,GeV is the lower energy limit of 4FHL and was not adjusted to the data, but the test itself was not planned. We therefore repeated it for seven boundaries between 30 and 100\,GeV, kept the strongest drop, and calibrated this search in the same way (Appendix~\ref{app:scan}). The probability becomes 0.020 for the global and 0.023 for the local baseline. A one-sided probability of 0.02 corresponds to $2.0\sigma$ of a Gaussian distribution. The scan does not account for the fact that the data themselves suggested the test, so the true significance is lower.

\textit{Result in the source frame.} We repeated the analysis with the source-frame energies $\erest=E(1+z)$. The drop is weaker and depends on the baseline. With the local baseline $k$ falls from 1.46--1.63 below 100\,GeV to 1.03 at 100--200\,GeV; with the global baseline it stays between 1.32 and 1.71 up to 200\,GeV. The scan gives probabilities of 0.16 (global) and 0.07 (local). A cutoff at a fixed source-frame energy, such as absorption on Ly$\alpha$ photons, should appear sharper in the source frame than in the observed frame, because the sources have different redshifts. We see the opposite, but neither result is strong enough to prefer one frame. We treat the drop as tentative.

\textit{Effects other than the spectrum.} Absorption by the extragalactic background light does not produce the drop: it does not change with time, reduces flare and quiet photons of a source by the same factor, and cancels in $k$. Background events that pass the $P_{\rm src}$ cut follow the exposure and are most common at 20--30\,GeV, where the point-spread function is widest. They lower $k$ at low energy, which is opposite to the drop, and they are few (about 1\% of the selected photons in PKS\,1510$-$089; Appendix~\ref{app:1510}). The effect of photons on the flux of their own bin is also small: removing it changes $R$ only from 1.114 to 1.117 (Section~\ref{sec:choices}). One effect remains untested. Different sources dominate different energy bands, and we assume the same $k$ for all of them. If the sources that contribute most above 50\,GeV have a smaller $k$ at all energies, the stacked $k$ would drop even if no source changed its behaviour with energy.

\begin{deluxetable*}{lcccccc}
\tablecaption{Flare excess in bands of photon energy for the 25 FSRQs with flare bins.\label{tab:energy}}
\tablehead{\colhead{Band (GeV)} & \colhead{$N$} & \colhead{$N_{\rm obs}$} & \colhead{$N_{\rm exp}$} & \colhead{$R$} & \colhead{$k$, global} & \colhead{$k$, local}}
\startdata
\multicolumn{7}{l}{Observed frame} \\
20--30 & 1157 & 824 & 740.8 & 1.112 & 1.48 (1.07--2.06) & 1.61 (1.13--2.18) \\
30--50 & 596 & 444 & 385.1 & 1.153 & 1.78 (1.10--2.83) & 1.52 (0.92--2.15) \\
50--100 & 215 & 133 & 128.6 & 1.034 & 1.11 (0.78--1.66) & 0.94 (0.54--1.45) \\
$\ge100$ & 37 & 20 & 21.6 & 0.926 & 0.79 (0.33--1.94) & 0.83 (0.31--1.84) \\
\multicolumn{7}{l}{Source frame, $\erest=E(1+z)$} \\
25--50 & 833 & 598 & 556.2 & 1.075 & 1.32 (0.92--2.10) & 1.46 (0.99--2.19) \\
50--100 & 963 & 693 & 599.8 & 1.155 & 1.71 (1.14--2.36) & 1.63 (1.06--2.14) \\
100--200 & 184 & 117 & 105.7 & 1.107 & 1.39 (0.92--2.29) & 1.03 (0.56--1.64) \\
$\ge200$ & 25 & 13 & 14.3 & 0.909 & 0.73 (0.29--1.93) & 0.82 (0.21--1.89) \\
\enddata
\tablecomments{$N$: photons with $P_{\rm src}\ge0.9$ of the 25 sources with flare bins, in good time bins (2005 of the 2191 photons). $N_{\rm obs}$ and $N_{\rm exp}$: photons in flare bins and their Null B expectation, global baseline. $R=N_{\rm obs}/N_{\rm exp}$; unlike $k$, it cannot be compared directly between bands (Section~\ref{sec:energy}). $k$: maximum-likelihood flare factor, with 95\% source-bootstrap intervals. Above 100\,GeV this selection has 37 photons, not the 41 of Section~\ref{sec:vhe}, which include the two sources without flare bins.}
\end{deluxetable*}

\subsection{Comparison sample}\label{sec:comparison}

The eight comparison blazars give $R=1.03$ with the global baseline (3 sources with an excess, 5 with a deficit) and $R=1.19$ with the local one (3 with an excess, 4 with a deficit; $z_\phi=+2.0$). Both bootstrap intervals include 1 (Table~\ref{tab:stack}), and \texttt{SOURCEVETO} events give the same values. The local excess comes from PKS\,0903$-$57 alone, the source classified as an FSRQ by \citet{Goldoni2024}: without it, $R=0.99$ (global) and 0.91 (local). Adding PKS\,0903$-$57 to the FSRQs leaves their ratio unchanged (1.11 and 1.28).

An excess is found in 21 of 25 FSRQs but in only 3 of 8 comparison blazars. We compared these fractions after the main result was known, with a one-sided Fisher's exact test, which gives the probability of a difference at least this large if both samples had the same true fraction. It is 0.020 for the global baseline and 0.086 for the local one. The test assumes that the measurement bias is the same in both samples, which we have not checked. If the comparison blazars had the bias of the FSRQs and no hardening, 67\% of them (16.7 of 25) would show an excess, and 3 or fewer out of 8 would still occur in 9\% of cases. The difference between the samples is therefore suggestive at most. With eight sources, several of which show broad lines, the comparison sample cannot tell whether the effect depends on the BLR.

\subsection{Photons above 100\,GeV}\label{sec:vhe}

The FSRQs give 41 photons above 100\,GeV, of which 20 (49\%) arrive in flare bins. \citet{Naseef2026} find 24 of 47 (51\%) in their sample, but their sources, event class and flare definition differ from ours, so the two fractions are not directly comparable. To compare with our predictions we use the 37 photons from the 25 sources that have flare bins (Table~\ref{tab:energy}). The probabilities $p_A$ and $p_B$ of each source (Section~\ref{sec:nulls}) are applied to its photons above 100\,GeV and summed. Null A predicts about 9 photons in flare bins. Null B predicts 21.6 (58\%), and we observe 20 (54\%, with a binomial 95\% interval of 37--71\%).

The observed fraction agrees with Null B, that is, with hard photons that follow the GeV flux. It is also consistent with the excess seen for all photons: $k=1.49$ would give about 67\% of the photons in flare bins. With 37 photons the data cannot distinguish the two. They do show that finding about half of the VHE photons outside flares is not by itself evidence for a separate emission component that is active in quiescence, because a source whose hard photons follow the GeV flux gives the same fraction.

\subsection{PKS 1510--089}\label{sec:1510}

PKS\,1510$-$089 has the largest deficit in the sample: 59 photons in flare bins against 96 expected. \citet{Hess2023PKS1510} reported that its GeV and optical flux dropped on 2021 July 18 (MJD 59413) and stayed low, and we divided the data at this date. We chose the division after seeing the deficit, so it was not a planned test.

\textit{After 2021 July.} The source has no flare bins after MJD 59413, so we compare this period with the earlier quiet bins. The mean GeV flux was lower by a factor of 3.0, but the rate of photons above 20\,GeV per unit exposure was $1.19\pm0.26$ times the earlier quiet rate. The hard emission did not follow the GeV flux. If it had, 13.5 of the 92 photons in quiet bins would have arrived after the drop; we observe 35 (binomial probability $3\times10^{-8}$, or $z_\phi=3.9$ with $\phi=2.69$). Compared with all earlier bins, flares included, the GeV flux fell by a factor of 6.1 and the hard rate was $0.89\pm0.17$ times the earlier rate.

\textit{Before 2021 July.} The change in 2021 explains only about half of the deficit. If we use only the 116 photons before the drop, Null B predicts 78 in flare bins and we observe 59 ($z_\phi=-2.3$), which corresponds to $k\approx0.5$. The flares of PKS\,1510$-$089 were therefore already short of hard photons before the drop, although this comparison was also made afterwards and is only significant at about $2\sigma$.

\textit{Checks.} Background, neighbouring sources and exposure do not explain the photons after the drop (Appendix~\ref{app:1510}). We also fitted the spectrum above 20\,GeV separately in the two periods with the likelihood model of Section~\ref{sec:like} (divided at MJD 59400; no selected photon falls between MJD 59400 and 59413). The flux after the drop is $0.79\pm0.15$ times that before, in agreement with the photon rates. The photon index is $3.05\pm0.18$ before and $2.89\pm0.32$ after, so we see no significant change of the spectrum above 20\,GeV.

\begin{figure*}
\centering
\includegraphics[width=0.9\textwidth]{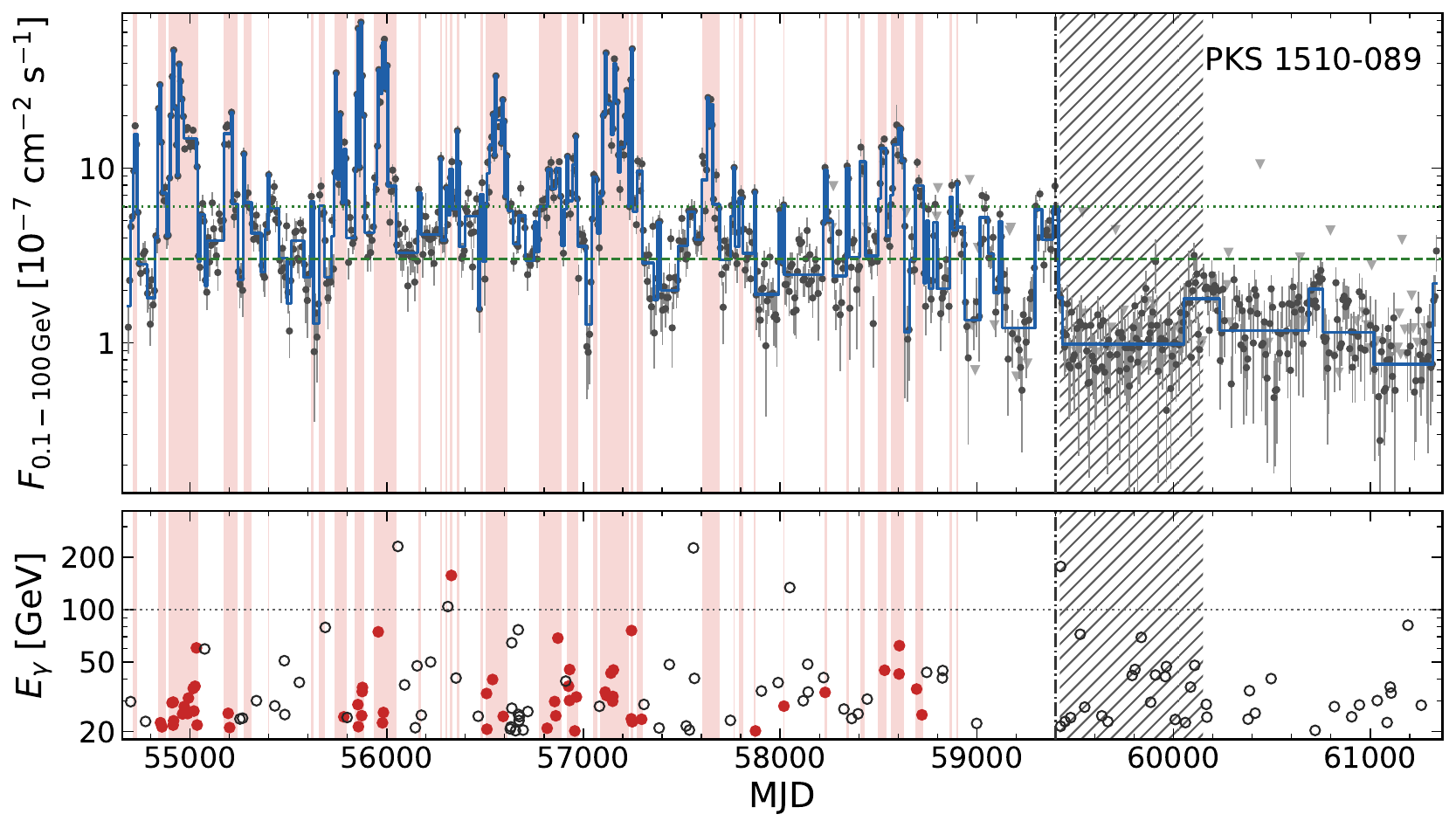}
\caption{PKS\,1510$-$089. Top: weekly 0.1--100\,GeV photon flux from the LCR, with upper limits as triangles, Bayesian blocks (solid blue), the baseline flux $\fb$ (dashed green), the flare threshold $2\fb$ (dotted green) and flare bins (shaded; global baseline). One upper limit near MJD 58431, from a bin with 2\% of the usual exposure, lies above the plotted range. Bottom: energies and arrival times of photons with $E\ge20$\,GeV and $P_{\rm src}\ge0.9$; filled red circles fall in flare bins and open black circles in quiet bins. The dotted line marks 100\,GeV. The vertical line marks MJD 59413 (2021 July 18), and the hatched band is the window found by the search without a fixed date (Section~\ref{sec:search}). After MJD 59413 there are no flare bins; the mean GeV flux is 3.0 times lower than in the earlier quiet bins, while the exposure-corrected rate of hard photons is $1.19\pm0.26$ times the earlier quiet rate. The flare bins contain 59 hard photons against 96 expected under Null B.}
\label{fig:1510}
\end{figure*}

\textit{Comparison with earlier work.} H.E.S.S. found no significant drop of the VHE flux, which changed by less than a factor of 2 \citep{Hess2023PKS1510}. They also found that the LAT spectrum above 100\,MeV became harder, with an index of 2.57 in the two weeks before the drop and 2.1 in the two weeks after it. This is what a steady hard component produces when the softer GeV emission fades. Our result shows that the hard emission remained at its earlier level for five years. It also agrees with the MAGIC detections in low states \citep{2018A&A...619A.159M} and with the indication of an excess above about 20\,GeV that \citet{2022MNRAS.515.5242D} found in the low-state LAT and MAGIC spectrum up to 2020 April. Figure~\ref{fig:1510} shows the light curve and the photon arrival times.

\subsection{Search for similar periods in all sources}\label{sec:search}

The date used for PKS\,1510$-$089 was chosen with knowledge of the result. We therefore searched all sources for periods with more hard photons than Null B predicts, without fixing any date in advance. This search was also added after the main result. We used all 43 analysed sources (27 FSRQs, eight comparison blazars and the eight FSRQs not in 4FHL), of which 37 have at least ten hard photons and were searched.

For each source we moved windows of 11 different lengths, from 1~week to 8~years, along the light curve. In each window we compared the observed number of photons $n$ with the Null~B expectation $e$ through the likelihood-ratio statistic $2[n\ln(n/e)-(n-e)]$, and kept the window with the largest value. We applied the same search to simulated data in which the photons follow Null B and the GeV fluxes vary within their errors (2000 simulations per source, and 20\,000 for five of the six sources in Table~\ref{tab:windows}). The fraction of simulations that reach the observed value gives a probability that accounts for the number of windows tried. Because 37 sources were tested, we then applied the correction of \citet{Benjamini1995}, which limits the expected fraction of false detections among the sources that are selected (the false discovery rate). We required a rate below 0.01.

\begin{deluxetable}{lcccc}
\tablecaption{Periods with more hard photons than expected under Null B, from the search in 37 sources.\label{tab:windows}}
\tablehead{\colhead{Source} & \colhead{Window (MJD)} & \colhead{$n$} & \colhead{$e$} & \colhead{$z_\phi$}}
\startdata
PKS\,1510$-$089 & 59422--60150 & 19 & 2.7 & 6.1 \\
OP\,313 & 60661--60724 & 106 & 18.8 & 12.8 \\
CTA\,102 & 57714--57805 & 50 & 17.4 & 5.4 \\
PKS\,0537$-$441 & 55271--55327 & 25 & 6.5 & 4.5 \\
3C\,454.3 & 56552--56566 & 6 & 0.3 & 6.9 \\
PKS\,1424$-$41 & 59793--59807 & 19 & 4.4 & 4.3 \\
\enddata
\tablecomments{$n$, $e$: observed and expected number of photons in the window. $z_\phi$: binomial significance of this window alone, with the variance increased by $\phi=2.69$; it does not include the number of windows tried, and it is only indicative where $e$ is small. The window of PKS\,1510$-$089 lies outside any flare. All bins of the other five windows are flare bins.}
\end{deluxetable}

Six sources pass (Table~\ref{tab:windows}). In five of them the window lies inside a bright GeV flare. These are single flares with more hard photons than the GeV flux predicts, the same behaviour that the stacked test measures, and not a sign of emission that is independent of the GeV flux. Only PKS\,1510$-$089 has an excess outside flares: 19 photons against 2.7 expected between MJD 59422 and 60150, while its GeV flux was 0.35 times the global baseline. None of the 20\,000 simulations reaches this excess ($p<5\times10^{-5}$). The window lies inside the period after MJD 59413 and contains 19 of its 35 photons. A search that does not know the date thus finds the steady hard emission of PKS\,1510$-$089 and no other case of this kind.

\section{BLR constraints on the location of the hard emission}\label{sec:blr}

Photons above 25.6\,GeV in the source frame can be absorbed by Ly$\alpha$ photons of the BLR, so their detection limits how deep inside the BLR they can be produced. We apply this to the hard photons in quiet bins. The method has one basic limitation: in the model used here, the minimum distance depends only on the photon energy and the disk luminosity. It cannot show whether flares and quiescent emission are produced at different places.

\subsection{Source-frame energies}

With the global baseline, 770 of the 2191 photons (35\%) arrive in quiet bins (quiet photons below). They come from 26 of the 27 FSRQs; TXS\,2241+406 has none. Of the 770, 186 (24\%) come from 4C\,+55.17 and TXS\,0800$-$034, which have no flare bins at all. The source-frame energies $\erest=E(1+z)$ all lie above the head-on pair-production threshold on Ly$\alpha$ photons, $(m_ec^2)^2/10.2\,{\rm eV}=25.6$\,GeV, and 437 of the 770 have more than twice this energy. The highest quiet-photon energies are 314\,GeV (PKS\,1510$-$089), 313\,GeV (GB6\,J0043+3426), 298\,GeV (TXS\,1720+102), 280\,GeV (PKS\,0454$-$234) and 278\,GeV (4C\,+55.17).

\subsection{Absorption on the broad-line region}

We computed the $\gamma\gamma$ optical depth on the BLR with \texttt{agnpy} \citep{2022A&A...660A..18N}, which implements the prescription of \citet{2016ApJ...830...94F}. To allow a direct comparison with \citet{Naseef2026}, we used the same model: a thin spherical shell of Ly$\alpha$ photons with luminosity $L_{\rm BLR}=0.1L_{\rm disk}$ and radius $\rly=10^{17}(L_{\rm disk}/10^{45}\,{\rm erg\,s^{-1}})^{1/2}$\,cm. Disk luminosities were taken from \citet{2021ApJS..253...46P} and are available for 25 of the 27 FSRQs (not for 4C\,+31.03 and PKS\,1313$-$333). For each photon we computed the optical depth $\tau_{\gamma\gamma}$ for emission at distances $r$ from the black hole between 0.3 and $10\,\rly$. We define $r_{\min}$ as the smallest distance beyond which $\tau_{\gamma\gamma}<1$ everywhere, that is, beyond which the photon has a good chance to escape. The grid has steps of $0.01\,\rly$ between 0.95 and $1.3\,\rly$ and $0.05\,\rly$ above, so $r_{\min}$ can be too high by up to one step. We therefore recomputed the largest values, quoted below, by bisection to $0.005\,\rly$. We checked the calculation against three known properties: inside the shell, $\tau_{\gamma\gamma}$ rises above zero at the Ly$\alpha$ threshold as it should (for 3C\,279 the calculation gives an observed energy of 16.8\,GeV, in agreement with the 16.7\,GeV expected from its redshift); it scales as $L_{\rm disk}^{1/2}$ at fixed $r/\rly$, and it depends on observed energy only through $\erest$.

All 761 quiet photons from these 25 sources have $r_{\min}\ge\rly$, and 491 of them (65\%) have $r_{\min}=\rly$. These 491 include every photon with $\erest$ below about 60\,GeV. They also include some photons of higher energy from sources with a faint disk, where the BLR absorbs less. For each source, the photon with the largest $r_{\min}$ gives the strongest constraint. In 22 of the 24 sources with quiet photons this photon requires $r>\rly$. The exceptions are TXS\,0800$-$034 and TXS\,1700+685 ($z\approx0.3$), whose photons barely exceed the threshold and have $r_{\min}=\rly$. The largest values are $1.52\,\rly$ (0.24\,pc) for 3C\,454.3, $1.48\,\rly$ (0.16\,pc) for 4C\,+55.17, $1.45\,\rly$ (0.11\,pc) for PKS\,1510$-$089 and $1.44\,\rly$ (0.16\,pc) for TXS\,0059+581. Within the model, $\tau_{\gamma\gamma}$ at fixed $r/\rly$ scales as $(L_{\rm BLR}/L_{\rm disk})\,L_{\rm disk}^{1/2}$; changing $L_{\rm disk}$ by a factor of 2 moves the value for PKS\,1510$-$089 from 1.45 to 1.39 and $1.52\,\rly$, and changing $L_{\rm BLR}/L_{\rm disk}$ to 0.05 or 0.2 moves it to about 1.35 and $1.60\,\rly$ (grid values, which can be up to $0.05\,\rly$ too high). With $L_{\rm BLR}/L_{\rm disk}=0.2$ the quiet photon with the largest $r_{\min}$ requires, in every source, $r>\rly$, and the largest value in the sample is about $1.60\,\rly$; with 0.05 it is about $1.45\,\rly$. The criterion $\tau_{\gamma\gamma}<1$ is a convention: a single photon escapes $\tau=2$ with probability 0.14, so the values describe where the emission becomes transparent, not a strict limit for each photon.

\begin{figure}
\centering
\includegraphics[width=\columnwidth]{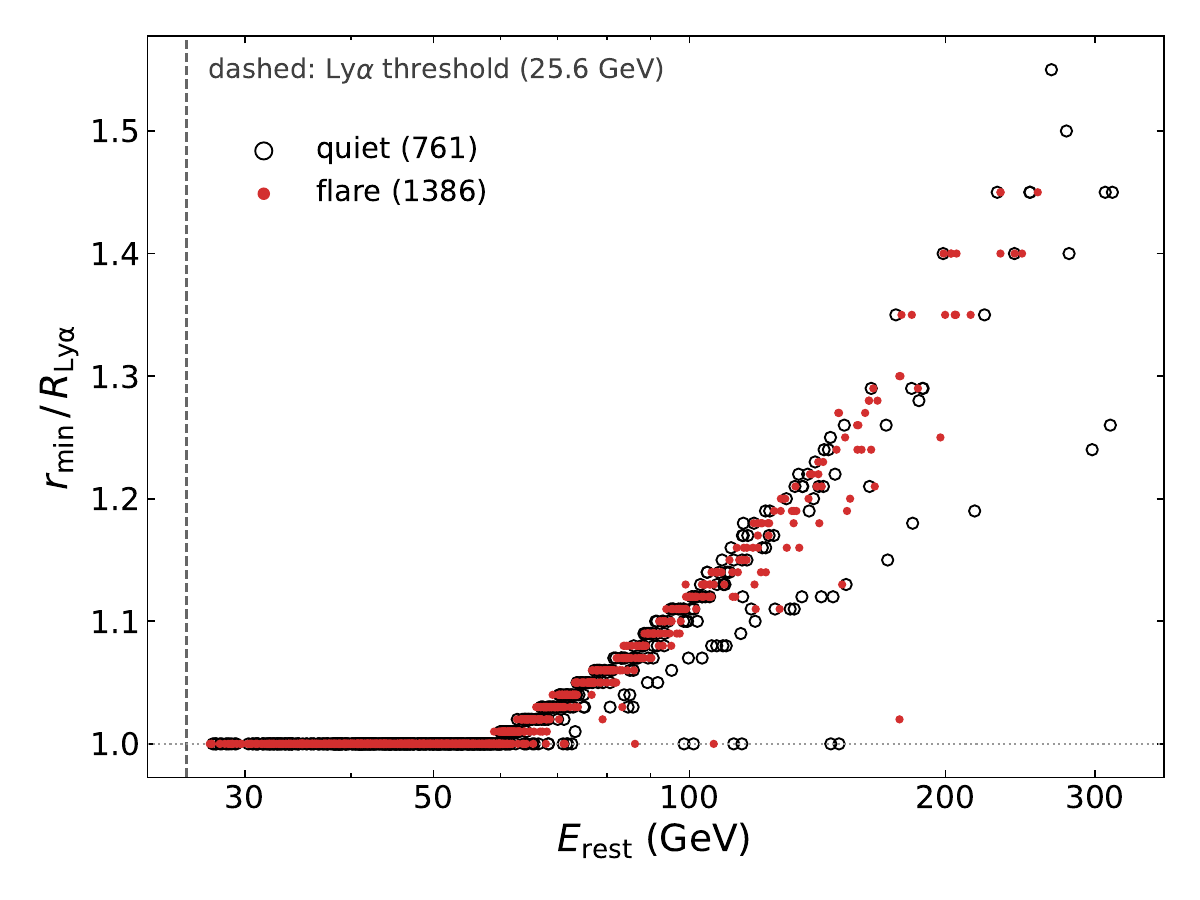}
\caption{Minimum distance $r_{\min}$ of the emitting region from the black hole, in units of the Ly$\alpha$ shell radius $\rly$, against source-frame photon energy, for the photons with $E\ge20$\,GeV and $P_{\rm src}\ge0.9$ of the 25 FSRQs with a disk luminosity. $r_{\min}$ is the smallest distance beyond which $\tau_{\gamma\gamma}<1$, computed with \texttt{agnpy} for a thin spherical Ly$\alpha$ shell with $L_{\rm BLR}=0.1L_{\rm disk}$ and $\rly=10^{17}(L_{\rm disk}/10^{45}\,{\rm erg\,s^{-1}})^{1/2}$\,cm. Open black circles: photons in quiet bins; small filled red points: photons in flare bins (global baseline). The dashed line marks the head-on Ly$\alpha$ threshold, 25.6\,GeV. Points below the main track come from sources with fainter disks. Steps above $1.3\,\rly$ reflect the grid spacing of $0.05\,\rly$.}
\label{fig:rmin}
\end{figure}

Figure~\ref{fig:rmin} shows $r_{\min}$ against $\erest$ for all photons. Below about 60\,GeV, $r_{\min}=\rly$: in a thin shell, photons that start just outside the shell meet BLR photons travelling in nearly the same direction, and the collision energy falls below threshold. For these photons the constraint therefore says no more than that $\erest$ exceeds the threshold. Above 60\,GeV $r_{\min}$ rises, to about $1.45\,\rly$ at 250--300\,GeV. Sources with fainter disks lie below the main track, because $\tau_{\gamma\gamma}$ at fixed $r/\rly$ scales as $L_{\rm disk}^{1/2}$.

For a given source and photon energy, quiet and flare photons have the same $r_{\min}$ by construction, because in this model $r_{\min}$ depends only on $\erest$ and $L_{\rm disk}$.

\section{Discussion}\label{sec:discussion}

\subsection{What the excess means}\label{sec:meaning}

Null B describes a source with a fixed spectral shape. The excess over Null B is 11\% with the global baseline, 17\% for the highest flare threshold and 27\% with the local baseline. After correction for the measurement bias, the first and the last become 8\% and 24\%. This suggests that in these FSRQs the emission above 20\,GeV rises more than the 0.1--100\,GeV flux during flares, that is, that the spectrum hardens on average. The change is small. For the 25 sources with flare bins, $k=1.49$ (Section~\ref{sec:energy}): flare bins carry about 1.5 times as many photons above 20\,GeV per unit 0.1--100\,GeV photon flux as quiet bins. The photon flux is dominated by photons near 0.1\,GeV, and for a power law with photon index $\Gamma$ the ratio of the photon flux above 20\,GeV to that above 0.1\,GeV is $(20/0.1)^{1-\Gamma}$. If the index falls by $\Delta\Gamma$, this ratio rises by a factor $200^{\Delta\Gamma}$. A factor of 1.49 therefore corresponds to $\Delta\Gamma\approx0.075$, with either baseline. Part of $k$ comes from the way the light curves are measured (Section~\ref{sec:energy}); correcting for this with the end-to-end simulations (Appendix~\ref{app:sims}) gives a true factor of about 1.36, or $\Delta\Gamma\approx0.06$. A second effect works in the other direction: the fixed-index fluxes overestimate the flare flux if the spectrum hardens (Section~\ref{sec:choices}), so $k$ and $\Delta\Gamma$ are somewhat underestimated. The conversion also assumes one power law from 0.1\,GeV to energies above 20\,GeV. FSRQ spectra are curved, so $\Delta\Gamma$ is an effective value. If the excess is concentrated at low energies, as the post hoc analysis of Section~\ref{sec:energy} suggests, this is an average over a spectrum that does not keep one shape above 20\,GeV. We need many sources for this measurement because each has few hard photons, not because the spectral change itself is too small to detect: the change of the GeV photon index can be measured in single sources when their flares are combined (Section~\ref{sec:causes}).

Hardening in flares agrees with the photon index measured directly in the LCR light curves (Section~\ref{sec:causes}) and with the flux and photon-index statistics of LAT light curves. For FSRQs as a class, the photon index is mildly anticorrelated with flux in 7-day and 30-day bins, while BL Lacs and blazars of uncertain type show the opposite trend \citep{2025PhRvD.111l3052S}. Among VHE-detected FSRQs, nine of eleven become harder when brighter in 3-day, 7-day and 30-day bins \citep{2025MNRAS.539.2185M}; seven of these nine are in our main sample (PKS\,0346$-$27, Ton\,599, PG\,1222+216, 3C\,279, OP\,313, OQ\,334 and PKS\,1441+25). The other two are PKS\,0903$-$57, which is in our comparison sample, and PKS\,0736+017, which is not in 4FHL and is one of the eight FSRQs added in the check of Section~\ref{sec:choices}. The trend is often clearer during individual flaring periods than over a full light curve \citep{2024ApJ...977..111A}. Our test looks for the same tendency in a different way. It uses the arrival times of the hardest photons instead of fitted indices and averages over many flares, and it finds a weaker change above 20\,GeV than the GeV photon index implies (Section~\ref{sec:causes}).

The excess does not mean that hard photons arrive only in flares. More than a third of them arrive in quiet bins, and the expected number in quiet bins under Null B is itself large. The picture is of a hard component that is present at all times, follows the GeV activity of most sources, and becomes relatively stronger in the strongest flares. The fraction of photons in flares does not show this unless it is compared with a prediction such as Null B.

\subsection{Possible causes of the hardening}\label{sec:causes}

In external Compton models, three effects can make the emission above 20\,GeV rise faster than the 0.1--100\,GeV flux during flares. The first concerns the electrons. If a flare accelerates electrons to higher energies, the high-energy end of the inverse Compton spectrum moves up, and the photons above 20\,GeV, which come from the most energetic electrons, increase more than the bulk of the GeV flux. Harder-when-brighter trends in LAT light curves are usually read in this way \citep{2024ApJ...977..111A,2025MNRAS.539.2185M}. The second concerns the seed photons. When jet electrons scatter BLR photons, the scattering enters the Klein$-$Nishina regime at observed energies of a few to tens of GeV, which suppresses the hardest emission \citep{Cerruti2013}. Infrared photons from the torus have energies about 30 times lower, and for them this happens only at much higher energies. A flare produced farther out, where torus photons dominate, would give a harder spectrum above 20\,GeV. The third is absorption: emission produced beyond the BLR loses fewer photons to pair production than emission produced inside it.

The first effect predicts that the hardening continues to the highest energies. We can test this by comparing the change of the GeV photon index with that of the hard photons, a comparison that we added after the main result was known. The free-index LCR fits give the 0.1--100\,GeV photon index of each bin. In the bins where this index is constrained (the conditions of Appendix~\ref{app:freeidx}), the index is lower in flare bins than in quiet bins in 23 of 25 FSRQs (one-sided sign-test probability $10^{-5}$), by 0.16 on average (inverse-variance weighted; median 0.15). If the spectrum kept one power law from 0.1\,GeV to beyond 20\,GeV, a change of this size would give $k\approx2.3$, more photons above 20\,GeV in flares than we observe. Curvature does not remove the gap. With the 4FGL-DR4 log-parabola shapes of 25 sources, the same change at fixed curvature gives $k\approx2.5$ (2.39--2.76). Matching both the index change and $k=1.49$ requires the curvature parameter $\beta$, typically 0.08, to increase by 0.03--0.04 in flares (median 0.035; 0.028--0.045 between sources), about 40\% of its value. The value of $\beta$ does not depend on the pivot energy, but the required increase does, because the index change is measured at a given energy; we used the 4FGL pivot energy of each source. To judge the gap between the predicted $k\approx2.3$ and the measured 1.49, we compared them in $\ln k$. The error combines that of the index change (0.015, or 0.08 in $\ln k$) with that of the measured $k$ (0.19 in $\ln k$, from the bootstrap interval). The difference is about $2\sigma$, or about $2.6\sigma$ if the bias-corrected $k=1.36$ is used. With the same weights, the hard-photon excess of each source corresponds to a change of only 0.08, close to the stacked value of 0.075 (Section~\ref{sec:meaning}), and to about 0.06 after the measurement bias of $k$ is removed. The two measures follow each other from source to source (correlation coefficient 0.76, two-sided probability 0.004, for the 12 sources with index changes measured to better than 0.03), but the hard photons rise only a third to a half as much as the GeV index predicts. In 3C\,279 the index hardens by 0.15 while the hard photons imply 0.02. If the gap comes from the BLR, it should be absent in BL Lacs, which lack a bright BLR. In a companion study of 111 BL Lacs \citep{Akbar2026BLL} the two measures agree: the index changes by $+0.003$ in high-synchrotron-peaked sources, against $-0.012$ implied by the hard photons, and by $-0.054$ in the other BL Lacs, against $-0.064$. The second value comes mostly from BL\,Lac itself. This is consistent with a role of the BLR in FSRQs but does not prove it, because the index changes in BL Lacs are much smaller and a gap would be harder to see. Only bins with TS~$\ge25$ carry an index in the main measurement, so quiet bins enter only when they are relatively bright. With the cut at TS~$\ge9$ or TS~$\ge100$ instead, the weighted index change lies between 0.153 and 0.165, within its uncertainty of 0.015.

In FSRQs, therefore, the spectrum hardens at GeV energies during flares, but part of the gain is lost above 20\,GeV, and above 50\,GeV none of it is detected, although the uncertainty is large (Section~\ref{sec:energy}). The first effect alone would carry the hardening to the highest energies, so, if the drop is real, it points to the second or the third. The photons above 20\,GeV point the same way, though not significantly. A power law fitted by maximum likelihood to the photons with $P_{\rm src}\ge0.9$ in flare and in quiet bins gives an index above 20\,GeV that is higher, that is softer, in flares by 0.21 for the 18 sources with at least five photons in each state. The error of this weighted mean from the per-source fits is 0.14, while a bootstrap over sources gives a 95\% interval of 0.02--0.42 and a permutation test a probability of 0.05; the bootstrap does not carry the fit errors of the single sources, so we take the larger error. With $P_{\rm src}\ge0.99$ the change is $0.09\pm0.18$. The difference is not significant. It uses the same photons as the band analysis, so it is not an independent result.

The energy dependence separates the three effects better than the index alone. If flares only extended the electron spectrum to higher energies, $k$ would grow with photon energy. A spectral break at the same energy in both states would leave $k$ constant above the break. If the drop of Section~\ref{sec:energy} is real, $k$ falls from about 1.5 at 20--30\,GeV to 1.06 (95\% interval 0.69--1.67) above 50\,GeV, so above 50\,GeV the flare spectrum steepens more than the quiescent one. The required increase of $\beta$ measures the size of this steepening, not its cause. Klein$-$Nishina suppression of scattering on BLR photons, or absorption on the BLR, would do this if flares are produced deeper in the BLR photon field than the quiescent emission. There is a difficulty with this picture. The flare photons that we detect above 200\,GeV in the source frame must come from beyond about $1.4\,\rly$ (Section~\ref{sec:blr}), outside the region where the BLR absorbs them. One small emitting region cannot be both deep in the BLR and outside it, so this explanation needs an extended region, a second region farther out, or flares at different distances. Our data do not test these possibilities. Klein$-$Nishina suppression and absorption both act in the source frame, where the drop is weaker than in the observed frame and depends on the baseline (Section~\ref{sec:energy}). A cutoff of this kind should be sharper in the source frame, so the energy dependence gives at most weak support to either.

In the thin-shell model, photons of the same source-frame energy need the same distance in both states (Section~\ref{sec:blr}), so the BLR constraint cannot show whether flares are produced at a different radius from the quiescent emission. The comparison of strong and weaker flares (Section~\ref{sec:choices}) does not help either, because most of its photons lie below 50\,GeV.

\subsection{A steady hard component in PKS 1510--089}

PKS\,1510$-$089 is the one source that clearly departs from this picture. After 2021 its rate above 20\,GeV stayed at the level of its earlier quiet state, while its GeV flux fell to 0.33 of that state. \citet{Hess2023PKS1510} found no significant drop at VHE and only a small change in X-rays (less than a factor of 2 in both), and argued that the steady emission comes from a region separate from the one that faded. The rate after 2021 is a mean over five years, and the yearly counts are consistent with a constant rate (Appendix~\ref{app:1510}); the window of Section~\ref{sec:search} holds 19 of the 35 photons in 38\% of the period, but it was chosen as the window with the largest excess. The flares before 2021 July were also short of hard photons and account for about half of the total deficit (Section~\ref{sec:1510}). This is consistent with the softer-when-brighter trend of the source in LAT light curves \citep{2025MNRAS.539.2185M}. A steady hard component that was already present before 2021 would produce both results, because it adds hard photons in quiet bins but does not grow in flares. Broadband models of the source have often used seed photons from the dusty torus, for the X-ray to $\gamma$-ray emission before it was detected at VHE \citep{Kataoka2008}, and from both the BLR and the torus once VHE data were included \citep{Barnacka2014}. A hard component made farther out, where torus photons dominate, would be little affected by changes in the inner jet, which fits the behaviour we see after 2021. \citet{2022MNRAS.515.5242D} instead attribute the hard low-state emission to electromagnetic cascades from proton--proton interactions on BLR matter. Our timing data do not separate these models; they show only that the hard component did not fade with the GeV emission. Several other FSRQs have photons above 250\,GeV in the source frame in quiet bins (Section~\ref{sec:blr}), but none of them shows a change as clear as PKS\,1510$-$089, although with the available photon counts a similar steady component would go unnoticed in most of them.

\subsection{Flares with fewer hard photons than expected}\label{sec:deficits}

PKS\,1510$-$089 is not the only case in which flares contain fewer hard photons than the GeV flux predicts. In 3C\,454.3 the 2009--2010 outbursts, the brightest in the sample, fall below Null B, and the net excess of the source (60 against 56.1) comes from the 2014--2016 flares (Figure~\ref{fig:method}). The LAT spectrum of 3C\,454.3 in bright states has a strong break at 2--3\,GeV, with photon indices of about 2.3 below and 3.5 above the break \citep{Abdo2009_3C454}, and the break energy changed little during the 2009 December and 2010 April outbursts while the flux changed by an order of magnitude \citep{Ackermann2010_3C454}. A steep spectrum alone does not explain the shortfall. It gives few photons above 20\,GeV in every state, and Null B already allows for this because it compares each source with itself. A break that stays at the same energy with the same indices also keeps the spectral shape fixed, which is exactly Null B. A shortfall in flares requires a spectrum above 20\,GeV that is steeper, relative to the GeV flux, in the 2009--2010 flares than at other times, for example because the index above the break was larger or the spectrum was cut off at lower energy. We have not measured this. The break has been attributed to Compton-scattered disk and BLR radiation \citep{Finke2010}, to Klein$-$Nishina effects \citep{Cerruti2013}, and to absorption on He\,{\sc ii} recombination radiation in the BLR \citep{2010ApJ...717L.118P}, all of which tie the bright 2009--2010 emission to the BLR. Among the sources with at least 60 photons, the only one besides PKS\,1510$-$089 with a net deficit is PKS\,0454$-$234 (49 against 51.9). Because Null B fixes the number of photons of each source, a shortfall in some flares of a source partly reflects an excess in others: in 3C\,454.3 the 2009--2010 shortfall is measured relative to the 2014--2016 excess. PKS\,1510$-$089 combines two effects. Its flares before 2021 July contain fewer hard photons than Null B predicts, as in 3C\,454.3, and after 2021 July its hard-photon rate did not fall with the GeV flux (Section~\ref{sec:1510}). These cases show that the stacked excess is an average over flares that behave differently, not a property of every flare.

\subsection{The comparison blazars}\label{sec:comp_disc}

The comparison blazars show no significant excess, and their difference from the FSRQs is suggestive at most (Section~\ref{sec:comparison}). The sample is also not free of BLR emission: several of these sources show broad lines in low states, and \citet{Goldoni2024} classify PKS\,0903$-$57 as an FSRQ. The companion study of 111 BL Lacs \citep{Akbar2026BLL} gives a better comparison. After correction for the measurement bias, the high-synchrotron-peaked sources give a ratio of 1.06 (0.99--1.14). This cannot be compared directly with the 1.08 of the FSRQs, because these BL Lacs spend much less time in flares, and the same hardening then gives a larger $R$. The flare factor allows the comparison. It is $k=1.11$ (1.03--1.24) for the high-synchrotron-peaked sources, lower than the 1.49 of the FSRQs, but the interval of the FSRQs (1.03--2.15) includes it. For the intermediate- and low-synchrotron-peaked sources $k=1.37$ (1.11--1.61), close to the FSRQs, but this value depends on a rule for failed light-curve bins that was added after the first comparison. The BL Lacs therefore suggest, but do not establish, that the hardening can occur without a bright external photon field.

\subsection{Location of the emitting region}

In the thin-shell model, the hardest quiet photons of the four most constraining sources require emission at least 1.44--1.52\,$\rly$ from the black hole. \citet{Naseef2026} used the same model and found 1.1--1.4\,$\rly$ for their VHE photons. For PKS\,1510$-$089 the same 231\,GeV photon gives $1.45\,\rly$ here and $1.2\,\rly$ in their work. With their highest-energy photon of each of the nine sources that both studies constrain, our disk luminosities and the same model, $\tau_{\gamma\gamma}$ at the distance they quote is 1.3--4.0 for eight of them (4.0 for PKS\,1510$-$089 at $1.2\,\rly$); only for PKS\,0346$-$27 is it below 1. In this model their values are therefore not distances at which $\tau_{\gamma\gamma}$ falls below 1. We could not trace the difference, which may lie in the disk luminosities or in how the distances were read from their curves. The constraint applies equally to flares, and it depends on the geometry of the BLR. In a thin shell the absorption drops to zero just outside the shell. In a stratified BLR, lower-ionisation lines such as H$\beta$ lie farther out than Ly$\alpha$ and keep absorbing photons above about 100\,GeV beyond $\rly$, which would push $r_{\min}$ outward for the hardest photons. The dusty torus, which we have not included, absorbs only photons above about 1\,TeV in the source frame and does not affect the energies considered here. Our constraint is therefore a lower limit on the distance within this specific model, not a measurement \citep[see also][]{2018MNRAS.477.4749C}.

\subsection{Implications for VHE observations}\label{sec:implications}

Most FSRQs detected by Cherenkov telescopes were observed after GeV flares \citep{2011ApJ...730L...8A,2015ApJ...815L..22A,2015ApJ...815L..23A,2021A&A...647A.163M}. Our result puts a number on this strategy: per unit GeV photon flux, flare bins carry about 1.4 times as many photons above 20\,GeV as quiet bins, after correcting $k$ for its measurement bias. Above 50\,GeV, however, we detect no gain: $k=1.06$, or about 0.95 after the bias correction, with a one-sided upper limit of 1.56 (Section~\ref{sec:energy}). If this holds at VHE, a GeV flare raises the expected rate about in proportion to the GeV flux, not faster. More than a third of the hard photons in our sample arrive in quiet bins, and in PKS\,1510$-$089 the hard emission did not decline with the GeV flux at all. Observations of bright FSRQs in low states remain worthwhile, and the LAT can identify the sources whose hard emission stays high when the GeV flux falls. \citet{2026ApJS..282...35A} found VHE photons from quiescent states of high-synchrotron-peaked BL Lacs. The same test applied to such sources shows that these photons do not require a separate quiescent component either \citep{Akbar2026BLL}.

\subsection{Limitations}

Null B uses the fixed-index 0.1--100\,GeV flux as a proxy for the rate above 20\,GeV; the free-index check (Appendix~\ref{app:checks}) suggests that this makes the test conservative. The 4FHL selection favours sources with many hard photons, so the sample is not representative of FSRQs in general. Flares shorter than a weekly or monthly bin are diluted, which works against finding an excess. The test measures an average over sources and flares and does not show that every flare hardens; individual flares can go the other way (Section~\ref{sec:deficits}). The size of the excess depends on how bins with only upper limits and the faintest detections are treated (1.05--1.15; Section~\ref{sec:choices}), and under some of these treatments the bootstrap places 5--11\% of the ratios at or below 1. The energy dependence of Section~\ref{sec:energy}, the photon-index comparison of Section~\ref{sec:causes}, the split of PKS\,1510$-$089 at MJD 59413 and the window search were not planned tests, and the drop with energy is about $2\sigma$ once the choice of boundary is included. The simulations of Appendix~\ref{app:sims} and the window search do not include the measured overdispersion. The photons after 2024 August 30, which 4FHL did not use, are too few to confirm the excess on their own (Section~\ref{sec:energy}). The comparison sample is too small and too mixed to test whether the effect depends on the BLR. We did not measure the flare ratio in a control band at 1--3\,GeV, which would need a new photon selection for every source.

\section{Summary}\label{sec:summary}

We tested whether the hardest LAT photons from FSRQs follow their GeV flares, using 2191 photons above 20\,GeV from 27 sources, flare states defined in advance, and exposure-weighted null hypotheses.
\begin{itemize}
\item Flares contain 1421 hard photons, against 1276 expected if the hard-photon rate followed the GeV flux. The ratio is $R=1.11$ (95\% interval 1.01--1.19). Errors in the measured light curves alone give 1.03 on average, and after correction for this bias the ratio is $R_{\rm corr}=1.08$ (0.98--1.16), so the interval still allows no excess. The size of the excess depends on how faint bins are treated ($R=1.05$--1.15).
\item For flares defined relative to the surrounding year the excess is larger ($R=1.27$, or 1.24 after correction, with an interval of 0.99--1.45). It comes from the strongest flares, above three times the baseline; weaker flares behave like quiet bins.
\item The excess is not detected above 50\,GeV. The flare factor $k$, the enhancement of hard photons per unit GeV flux in flares relative to quiet bins, is 1.06 (0.69--1.67) there and 1.48 at 20--30\,GeV. This analysis was not planned, the drop has a probability of about 0.02, and it is weaker in the source frame, so we treat it as tentative.
\item The 0.1--100\,GeV photon index hardens in flares in 23 of 25 sources, by about 0.16, while the hard photons imply 0.06--0.08: part of the GeV hardening does not carry through to energies above 20\,GeV. With curved spectra the gap remains, and closing it needs about 0.03--0.04 more curvature in flares.
\item The excess is the same with photons that 4FHL did not use, with \texttt{SOURCEVETO} events, without the photons above 100\,GeV, and when the eight FSRQs not in 4FHL are added; with free-index fluxes as the reference it becomes slightly larger.
\item Eight Compton-dominated comparison blazars show no significant excess, but they are too few and too mixed to show whether the effect depends on the BLR.
\item Above 100\,GeV about half of the photons arrive in flares, as expected if they follow the GeV flux. A fraction near one half is therefore not by itself evidence for a separate emission component in quiescence.
\item After 2021 July PKS\,1510$-$089 has no flare bins. Its GeV flux was 3.0 times lower than in its earlier quiet bins, while its rate above 20\,GeV stayed at the earlier quiet level ($1.19\pm0.26$). Its flares before that date were already short of hard photons. A search of all sources for windows with more hard photons than the GeV flux predicts finds this source as the only one with such an excess outside GeV flares.
\item In a thin-shell Ly$\alpha$ BLR model, the hardest quiet photons require emission at least 1.44--1.52 times the shell radius from the black hole. With the same model, \citet{Naseef2026} report 1.1--1.4 times the radius. In this model flare photons of the same energy need the same distance by construction.
\end{itemize}

\begin{acknowledgments}
This work used data from the Fermi Large Area Telescope, retrieved from the Space Science Data Center of the Italian Space Agency, and the Fermi-LAT Light Curve Repository. This research made use of data and software provided by the Fermi Science Support Center.
\end{acknowledgments}

\section*{Data availability}
The LAT photon data and the Fermi-LAT Light Curve Repository are public. The scripts used for this work and their outputs are available from the corresponding author on reasonable request.

\facilities{Fermi (LAT)}
\software{Fermitools \citep{Fermitools2019}, agnpy \citep{2022A&A...660A..18N}, astropy \citep{Astropy2022}, numpy \citep{harris2020array}, matplotlib \citep{Hunter:2007}}

\appendix

\section{Checks of the main result}\label{app:checks}

This appendix gives the details of the checks summarised in Section~\ref{sec:choices} and Table~\ref{tab:choices}.

\subsection{Selection, own-bin photons and spectral index}\label{app:freeidx}

Three checks address the main ways the test could be biased. First, 16 of the 27 FSRQs are also in the list of \citet{Naseef2026}, which was selected on photons above 100\,GeV, and these photons are part of our test. Removing all photons above 100\,GeV (41 of 2191) gives a ratio of 1.117, a sign test of 22 against 3, and a bootstrap interval of 1.02--1.19; the local baseline gives 1.27. Second, the photons between 20 and 100\,GeV also belong to the data from which the LCR flux of their own bin is fitted, so a few of them could lift a bin into a flare. We removed their share of each bin's fitted flux (the sum of their source probabilities divided by the bin exposure averaged over the source spectrum) and rebuilt the flare states with the same rules; the ratio changes from 1.114 to 1.117. Third, the LCR fluxes are computed with a fixed photon index. If spectra harden during flares, a fixed-index fit puts too many photons at low energy and overestimates the flux in flare bins, which would make Null B expect too many flare photons. To test this we replaced the weights with the free-index LCR fluxes of the same bins and kept every flare and quiet label unchanged. The free-index curves contain failed fits: single-week fluxes up to $10^{7}$ times the source median, often repeated to three digits and falling on the same weeks in unrelated sources. We therefore used a free-index flux only where the bin is a fixed-index detection, the free fit has $\mathrm{TS}\ge25$ and a photon index between 1 and 4, the free flux is at most ten times the fixed-index flux, and the bin is not an isolated spike (more than 100 times the median flux and ten times any other bin). These conditions hold in 65\% of the detected bins of the 27 FSRQs; the other bins keep the fixed-index flux. The ratio rises to 1.146 (bootstrap 1.03--1.24; local baseline 1.33). The free-index flux is lower relative to the fixed-index flux in flare bins than in quiet bins (median ratio between the two states 0.95 over the 25 FSRQs with flare bins, and about 1.0 for the eight comparison blazars). The fixed-index test is therefore conservative. We keep it as the main test because the free-index fluxes are noisier ($\phi=3.16$), and in faint bins the free-index fit trades photon index against flux.

\subsection{Event class}\label{sec:veto}

Cosmic rays misclassified as photons are a larger fraction of the events at high energy. They arrive at a rate that follows exposure, not source activity, so they would dilute an excess rather than create one. To check this we repeated the full analysis with \texttt{SOURCEVETO} events (\texttt{evclass}=2048), the response \texttt{P8R3\_SOURCEVETO\_V3} and the matching isotropic template. The \texttt{SOURCEVETO} selection keeps 2114 of the photons with $P_{\rm src}\ge0.9$, 3.5\% fewer than \texttt{SOURCE}, and all 35 fits converge. The stacked ratio is 1.112 (1365 observed against 1228 expected), with the same sign test (21 against 4), a bootstrap interval of 1.005--1.19, $\phi=2.58$ and $z_\phi=+4.4$. The local baseline gives 1.26. PKS\,1510$-$089 keeps its deficit (58 against 95). Background events therefore do not drive the result.

\subsection{FSRQs not in 4FHL}

Finally, we added the eight FSRQs from \citet{Naseef2026} that are not in 4FHL (Section~\ref{sec:sample}), with the same light-curve rules, event selection and likelihood model. All eight fits converge, but the sources are faint above 20\,GeV: together they give 60 photons with $P_{\rm src}\ge0.9$ in good time bins, half of them from PKS\,1124$-$186. Their flare bins contain 45 photons against 34.7 expected under Null B (ratio 1.30), and five of the eight sources show an excess. With all 35 FSRQs the ratio is 1.118 (1466 against 1310.8), the sign test gives 26 against 7 ($p=6.6\times10^{-4}$ with probability 1/2 of an excess per source), the bootstrap interval is 1.01--1.20 and the corrected significance is $z_\phi=+4.8$. The local baseline gives 1.28 (763 against 598.1; $z_\phi=+5.1$). Leaving these sources out of the main sample therefore does not change the result.

\subsection{Simulations with a known answer}\label{app:sims}

We ran the stacked test on simulated photons with the real light curves, flare labels, exposures and photon numbers of each source. In each source the true hard-photon rate in a bin is proportional to the exposure times a true flux, multiplied by $k_{\rm true}$ in flare bins. The flare count is then binomial, and we drew $10^5$ samples for each case. The analysis is the one of the main test, with upper-limit bins at half their limit. Without hardening ($k_{\rm true}=1$) the stacked ratio is 1.000 (95\% range 0.970--1.030), and 21 or more sources show an excess in $3\times10^{-4}$ of the samples. Drawing the true fluxes of detected bins from their errors, so that flares are selected partly on noise, gives the same result. Setting the true flux of upper-limit bins to 0, 0.1, 0.25 and 1 times the limit gives ratios of 1.040, 1.031, 1.019 and 0.966 (local baseline: 1.038, 1.030, 1.018 and 0.968). With $k_{\rm true}=1.39$ and half-limit fluxes the ratio is 1.094, and with $k_{\rm true}=1.39$ and one quarter of the limit it is 1.111, close to the observed 1.114. On the draws with $k_{\rm true}=1.39$, a simpler estimate of $k$ from the summed counts, $[N_{\rm obs}/(N-N_{\rm obs})]/[N_{\rm exp}/(N-N_{\rm exp})]$ with $N$ the total number of photons, returns 1.31. It is biased towards 1, because sources with $p_{B,s}$ close to 1 can change their odds only a little, and we therefore use the maximum-likelihood $k$. The maximum-likelihood $k$ assumes the model used to draw the photons, and in simulations of 25 sources with a similar spread of $p_{B,s}$ it recovers $k_{\rm true}$ to within 0.003. The draws have no overdispersion, so these ranges are narrower than those of the data; the shifts of the mean ratio do not depend on this.

The simulations above draw photons from the measured light curves. To include the way the light curves themselves are measured, we also ran an end-to-end simulation. For each source the true flux of a bin is the Bayesian-block flux times a lognormal scatter, with the flux of bins that are upper limits in the data scaled by a factor chosen so that the simulated fraction of upper limits matches the real one. Each true flux is then measured with the error model of the real detections ($\sigma^2=aF+b$, fitted per source), turned into a TS, and reported as an upper limit if $\mathrm{TS}<4$, with the limit set from the real limits. Bayesian blocks and flare labels are rebuilt with the rules of Section~\ref{sec:states}, and photons are drawn from the true flux with $k_{\rm true}=1$. The analysis then uses only the measured fluxes, with upper-limit bins at half their limit. The simulated fractions of upper-limit bins, flare bins and detections with $\mathrm{TS}<25$ match the real ones within 0.05 in 24 of the 27 sources; the exceptions are 4C\,+55.17, TXS\,0059+581 and PKS\,1958$-$179, mostly in the fraction of faint detections. In 500 simulations the stacked ratio is 1.030 (95\% range 1.003--1.057), 16.7 sources show an excess on average, 21 or more in 4.4\% of the simulations, and the maximum-likelihood $k$ has a median of 1.11 (95\% range 1.01--1.22). With $k_{\rm true}=1.49$ (300 simulations) the stacked ratio is 1.132 (95\% range 1.104--1.162), 23.5 sources show an excess on average, and the median $k$ is 1.63 (1.45--1.83). With the local baseline and $k_{\rm true}=1$, the stacked ratio is 1.021 (0.959--1.084), 13.1 sources show an excess on average, 19 or more in 0.2\% of the simulations, and the median $k$ is 1.04 (0.94--1.14). In both baselines the bias of $k$ is the same in every energy band (median 1.10--1.15 for the global and 1.01--1.05 for the local baseline), and the ratio of $k$ above 50\,GeV to $k$ at 20--30\,GeV has a median of 1.01. Interpolating in $\ln k$ between the two global cases, the observed $k=1.49$ corresponds to $k_{\rm true}\approx1.36$, and the observed ratio of 1.114 to $k_{\rm true}\approx1.39$.

\subsection{Scan of the energy boundary}\label{app:scan}

This section describes the test of the drop of $k$ with photon energy (Section~\ref{sec:energy}). For each boundary (30, 40, 50, 60, 70, 80 and 100\,GeV) we computed $D=\ln k_{\rm high}-\ln k_{\rm low}$ for the photons above and below it, and the fraction of source-bootstrap resamples with $D\ge0$. The statistic is the smallest of these fractions over the boundaries. Its null distribution comes from 300 simulations with the same $k$ at all energies, each with its own bootstrap, which gives the scan-corrected probability a Monte Carlo uncertainty of about 0.01. $k$ is the same on both sides of 30\,GeV (1.48 and 1.51) and first differs at 40\,GeV (1.63 below and 1.09 above). For the fixed boundary of 50\,GeV, $k$ above the boundary is 0.72 (global) and 0.57 (local) times that at 20--30\,GeV. If only the binomial scatter of the counts is simulated, without the scatter between sources, the one-sided probabilities of these drops are 0.021 and $2.5\times10^{-4}$. We use the calibrated bootstrap (0.008 for both) because it includes the scatter between sources. In the source frame we scanned boundaries from 40 to 200\,GeV. For a fixed boundary of 100\,GeV, compared with the 25--50\,GeV band, the calibrated probabilities are 0.37 (global) and 0.088 (local).

\section{Exposure, background and hard-photon rate of PKS 1510--089}\label{app:1510}

\begin{figure*}
\centering
\includegraphics[width=0.85\textwidth]{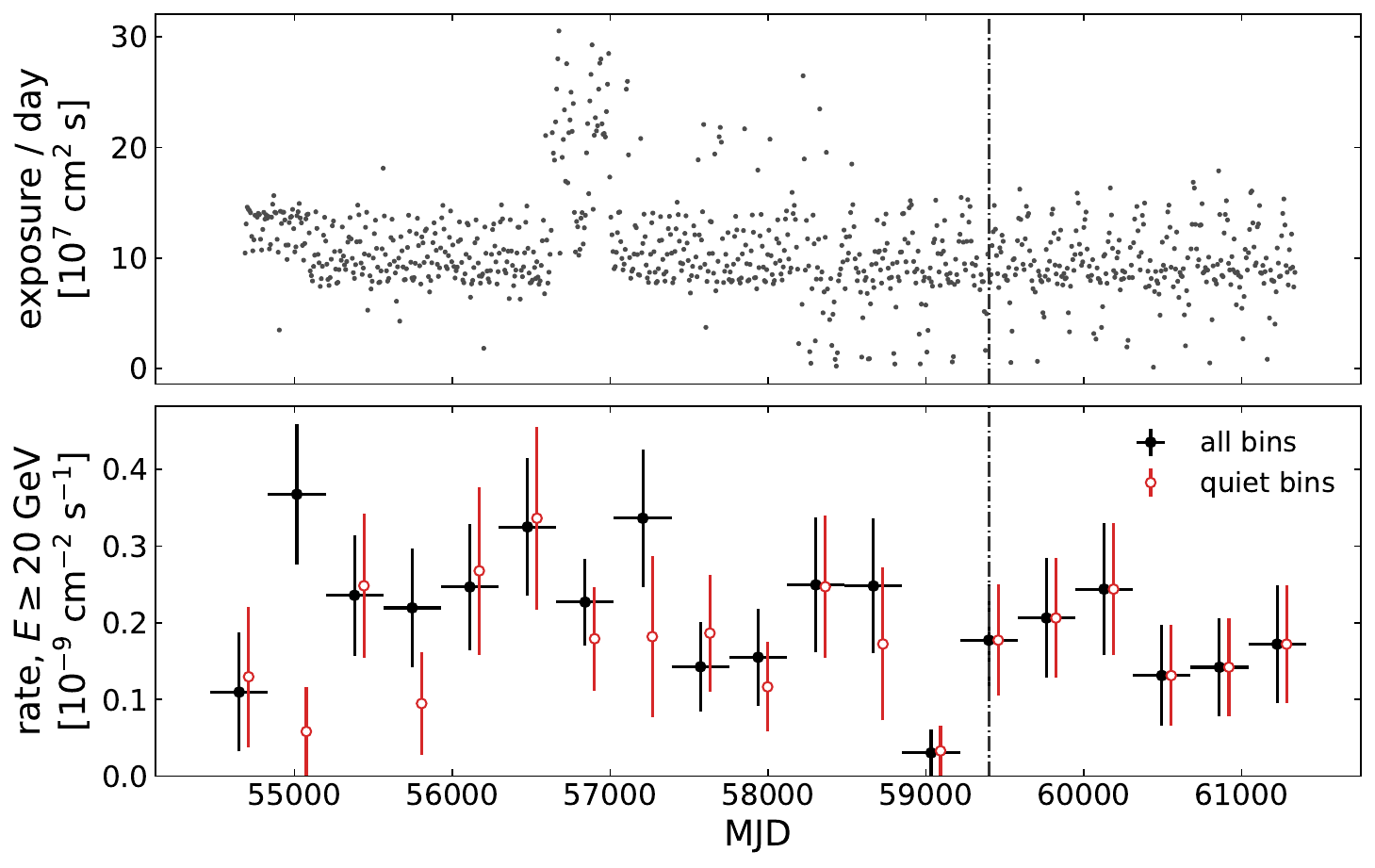}
\caption{PKS\,1510$-$089. Top: exposure per day of each light-curve bin. Bottom: rate of photons with $E\ge20$\,GeV and $P_{\rm src}\ge0.9$ per calendar year, in all bins (filled circles) and in quiet bins (open red circles, shifted by 60 days). Error bars are Poisson errors. The vertical line marks MJD 59413; the 2021 point contains bins on both sides of it. After this date there are no flare bins.}
\label{fig:1510exp}
\end{figure*}

Figure~\ref{fig:1510exp} shows the exposure of each light-curve bin and the yearly rate of photons above 20\,GeV with $P_{\rm src}\ge0.9$. The exposure per day was about twice the usual value in 2014--2015, and after 2018 a few bins have very low exposure. The exposure per day after MJD 59413 is 0.86 of that before. All rates below are photons per unit exposure.

The source has no flare bins after MJD 59413, so we compare the later period with the earlier quiet bins. The rate was $(0.165\pm0.022)\times10^{-9}$\,cm$^{-2}$\,s$^{-1}$ in the earlier quiet bins (57 photons), $(0.334\pm0.043)\times10^{-9}$ in the earlier flare bins (59 photons) and $(0.198\pm0.033)\times10^{-9}$ after the split (35 photons). Against the earlier quiet bins, the exposure-weighted 0.1--100\,GeV flux fell by a factor of 3.0, while the hard rate was $1.19\pm0.26$ times the earlier quiet rate. The yearly counts are consistent with a constant rate both in the earlier quiet bins (13 years, Monte Carlo probability 0.37) and after the split (the five calendar years after 2021, which is split by MJD 59413 and left out; 0.82). A Poisson fit with a linear trend in the logarithm of the rate gives $-0.028\pm0.037$ per year for the earlier quiet bins. Allowing for such a trend, the change at the split is $+0.35\pm0.42$ in the logarithm (probability 0.40). The quietest year, 2020, has 1 photon against 5.3 expected. The photons after the drop are not background. The 116 photons before and the 35 after MJD 59413 include about 1.1 and 0.5 expected background photons (the sum of $1-P_{\rm src}$). The distances of the photons from the source follow the same distribution in the two periods (Kolmogorov$-$Smirnov probability 0.52). The only other model sources within $1.5^\circ$ are 30--100 times fainter above 20\,GeV, and the rate of background events in the region did not change (ratio $0.99\pm0.14$). The likelihood fits of the two periods in Section~\ref{sec:1510} have a TS of 1048 before and 296 after the drop.

The bin with the largest upper limit (MJD 58431) has 2\% of the usual exposure and carries 0.5\% of the Null B expectation of the source.

\bibliography{fsrq_timing}{}
\bibliographystyle{aasjournal}

\end{document}

%% file: tab_sample.tex
\begingroup
\setlength{\tabcolsep}{3pt}
\begin{deluxetable}{lccccc}
\tabletypesize{\footnotesize}
\tablecaption{Sources analysed: the 27 FSRQs of the main sample, all from 4FHL, and the eight Compton-dominated comparison blazars from \citet{Naseef2026}, which are 4FHL BL Lacs or blazars of uncertain type.\label{tab:sample}}
\tablehead{\colhead{Source} & \colhead{4FGL} & \colhead{$z$} & \colhead{Cad.} & \colhead{$N_{\rm bins}$} & \colhead{$N_{20}$}}
\startdata
\multicolumn{6}{c}{FSRQs (27)} \\
\hline
GB6\,J0043+3426 & J0043.8+3425 & 0.969 & W & 939 & 87 \\
TXS\,0059+581 & J0102.8+5824 & 0.644 & W & 941 & 37 \\
4C\,+31.03 & J0112.8+3208 & 0.603 & M & 197 & 25 \\
PKS\,0215+015 & J0217.8+0144 & 1.715 & W & 943 & 20 \\
PKS\,0346$-$27 & J0348.5$-$2749 & 0.991 & W & 941 & 149 \\
PKS\,0454$-$234 & J0457.0$-$2324 & 1.003 & W & 941 & 151 \\
TXS\,0800$-$034 & J0803.2$-$0337 & 0.365 & M & 222 & 18 \\
4C\,+55.17 & J0957.6+5523 & 0.903 & W & 937 & 168 \\
Ton\,599 & J1159.5+2914 & 0.725 & W & 940 & 221 \\
PG\,1222+216 & J1224.9+2122 & 0.434 & W & 942 & 57 \\
3C\,279 & J1256.1$-$0547 & 0.536 & W & 941 & 128 \\
OP\,313 & J1310.5+3221 & 0.996 & W & 916 & 262 \\
PKS\,1313$-$333 & J1316.1$-$3338 & 1.210 & M & 222 & 19 \\
OQ\,334 & J1422.3+3223 & 0.682 & W & 940 & 68 \\
PKS\,1424$-$41 & J1427.9$-$4206 & 1.522 & W & 931 & 249 \\
PKS\,1441+25 & J1443.9+2501 & 0.940 & M & 222 & 39 \\
PKS\,1510$-$089 & J1512.8$-$0906 & 0.362 & W & 934 & 151 \\
3C\,345 & J1642.9+3948 & 0.593 & W & 938 & 37 \\
TXS\,1700+685 & J1700.0+6830 & 0.301 & W & 939 & 15 \\
TXS\,1720+102 & J1722.7+1014 & 0.732 & M & 221 & 10 \\
PKS\,1954$-$388 & J1958.0$-$3845 & 0.626 & W & 932 & 17 \\
PKS\,1958$-$179 & J2000.9$-$1748 & 0.654 & M & 221 & 19 \\
CTA\,102 & J2232.6+1143 & 1.032 & W & 944 & 80 \\
B2\,2234+28A & J2236.3+2828 & 0.790 & W & 942 & 36 \\
TXS\,2241+406 & J2244.2+4057 & 1.171 & M & 222 & 32 \\
3C\,454.3 & J2253.9+1609 & 0.859 & W & 942 & 73 \\
PKS\,2345$-$16 & J2348.0$-$1630 & 0.576 & W & 942 & 23 \\
\hline
\multicolumn{6}{c}{Comparison blazars (8)} \\
\hline
PKS\,0426$-$380 & J0428.6$-$3756 & 1.110 & W & 834 & 155 \\
MG2\,J043337+2905 & J0433.6+2905 & 0.910 & M & 222 & 45 \\
PKS\,0537$-$441 & J0538.8$-$4405 & 0.896 & W & 940 & 193 \\
OJ\,014 & J0811.4+0146 & 1.148 & W & 942 & 28 \\
PKS\,0903$-$57 & J0904.9$-$5734 & 0.262 & W & 940 & 160 \\
S5\,1027+74 & J1031.1+7442 & 0.123 & M & 222 & 24 \\
4C\,+01.28 & J1058.4+0133 & 0.891 & W & 938 & 46 \\
SBS\,1646+499 & J1647.5+4950 & 0.047 & M & 222 & 22 \\
\enddata
\tablecomments{Cad.: light-curve binning used for the flare states, W weekly and M monthly (Section~\ref{sec:lcr}). $N_{\rm bins}$: good time bins, those whose LCR fit converged. $N_{20}$: photons with $E\ge20$\,GeV and $P_{\rm src}\ge0.9$ in good time bins (\texttt{SOURCE} class). Redshifts of PKS\,0346$-$27, PKS\,0215+015 and PKS\,0426$-$380 are from optical spectroscopy, as described in Section~\ref{sec:sample}; that of PKS\,0903$-$57 is from \citet{Goldoni2024}.}
\end{deluxetable}
\endgroup